\documentclass{aa}  

\usepackage{txfonts}
\usepackage{multirow}
\usepackage{threeparttable}
\usepackage{longtable}
\usepackage{booktabs}

\newcommand{\revision}[1]{\textcolor{black}{#1}}
\newcommand{\oversim}[2]{\protect{\mbox{\lower0.5ex\vbox{%
  \baselineskip=0pt\lineskip=0.2ex
  \ialign{$\mathsurround=0pt #1\hfil##\hfil$\crcr#2\crcr\sim\crcr}}}}}
\usepackage{xcolor}
\usepackage[colorlinks=true,citecolor=blue]{hyperref}

\begin{document} 
\title{\vspace{-7ex} Local Line Dance: Tracing the Local Group motion with the Hubble Flow}
\titlerunning{Local Group motion from the Hubble flow}

\author{Jenny Wagner \inst{1}
        \and Igor D. Karachentsev \inst{2}
        \and Alisa A. Popova \inst{2}
        \and David Benisty \inst{3}
}

\institute{
Helsinki Institute of Physics, P.O. Box 64, FI-00014 University of Helsinki, Finland
\and
Special Astrophysical Observatory, Russian Academy of Sciences, Nizhny Arkhyz, Karachai-Cherkessian Republic 369167, Russia
\and
Department of Physics, Bar-Ilan University, 5290002 Ramat Gan, Israel
\\
\email{jenny.j.wagner@helsinki.fi; idkarach@gmail.com; david.benisty@biu.ac.il}
}

\date{}

\abstract
{Observations of radial velocities and Tip-of-the-Red-Giant-Branch-based distances $d < 5$~Mpc from the Local Group barycentre are presented for 78 isolated galaxies. 
A dozen new isolated dwarf galaxies within this volume are added, which currently lack accurate velocity or distance measurements. 
We use the 25 galaxies within $d_\mathrm{max}=2.75$~Mpc to obtain a local Hubble Constant of $H_0 = \revision{(72.7 \pm 3.3)}$~km/s/Mpc, and the total Local-Group mass \revision{$M(r_0)=(2.46\pm 0.63) \times 10^{12} M_\odot$ within the zero-velocity radius $r_0$} from a fit to a \revision{closed-form analytic} model of a sphere embedded in a Friedmann cosmology.
The radial velocity dispersion around the Hubble flow is low: $\sigma_\mathrm{v}=\revision{(31.1 \pm 3.5)}$~km/s.
The maximum extent of the Hubble flow \revision{$(2.625 \pm 0.125)$~Mpc} is consistently found by correlating the orientation change of Local Group's flattened structure with a change to higher $\sigma_\mathrm{v}$ \revision{and the LG-membership assignment via the main maximum-tidal-force disturber}.
The $\sigma_\mathrm{v}$ of isolated galaxies with $d<3.5$~Mpc depends little on their degree of isolation, gas resources, star formation activity, or even the fitting method. 
No significant bulk velocity is found.
Our results show that (i) the precision of $M$ mostly depends on the Hubble diagram around the zero-velocity surface, (ii) \revision{the local linear expansion}
is biased by \revision{the attraction from the Council of Giants}, (iii) \revision{the major infall model yields the most accurate approximation given Andromeda's almost radial infall to the Milky Way} (iv) \revision{bulk flows can arise due to an incorrect positioning of the barycentre} (v)
\revision{our reconstruction does not require additional dark matter beyond the halos of Milky Way and Andromeda.}}


\maketitle
\section{Introduction}
\label{sec:introduction}


Within the paradigm of our concordance cosmological model, $\Lambda$CDM, galaxies and their groups are surrounded by dark-matter halos, whose mass exceeds the mass of baryonic matter by tens of times. 
To determine the total mass of a halo, data on the  virial motions of dwarf satellites around a luminous central galaxy are typically used. 
\citet{lyn1981} and \citet{san1986} drew attention to estimating the mass of an attractor (a group or cluster of galaxies) from the gravitational retardation of the Hubble flow of galaxies around it. 
This, in turn, made it possible to compare independent estimates of the total mass on the scale of the halo's virial radius, $r_\mathrm{vir}$, and the radius of the zero-velocity sphere, $r_0$, which separates the region of gravitational influence of the attractor from the expanding volume of the universe.
\revision{Applying the method to the Virgo Cluster led \cite{tul1984} to find supporting evidence for a positive Cosmological Constant, $\Lambda$.}

\revision{The determination of the Hubble Constant, $H_0$, from a local volume around us as observers shows a surprisingly low radial velocity dispersion around the Hubble flow despite the presence of many non-linear structures. 
This ``coldness of the Hubble flow" was first found in a velocity field out to $cz < 10,000$~km/s by \cite{san1972}.  
The results were reproduced later by \citet{san1975}. 
\cite{san1986} was the first to extend this analysis to group-scale structures, particularly to the Local Group (LG). 
After persisting evidence for it over decades, \cite{bar2001} explained the cold Hubble flow of the LG as a consequence of a constant vacuum energy density attributed to $\Lambda$, supported by $N$-body simulations of \cite{gov1997} and \cite{mac2005}.
Yet, running directly comparable open-CDM ($\Lambda=0$) and $\Lambda$CDM constraint simulations and comparing the Hubble flows of LG analogues, \cite{hof2008} showed that the cold Hubble flow is not an evidence for a $\Lambda$-based dark energy density. Later \cite{ben2026} showed it for isolated clusters.}
\revision{The low radial velocity dispersion was later explained as a consequence of the sheet-like arrangement of structures in the Local Volume out to 10 Mpc around us \citet{ara2011}.
It was known since the 1950s that our Local Volume is highly anisotropic, but only the data quality and quantity of this century has enabled us to explore satellite planes to useful detail, see \cite{pee2023} and references therein for a historical overview, \cite{paw2021} for a recent overview of planar structures in the Local Universe, and \cite{wem2026} for a recent simulation-based analysis of the LG within such a seemingly very rare sheet-like structure \citep{ara2023}.}

\revision{At the same time, many models, for instance the infall of galaxies onto close-by attractors or the local expansion still rely on the assumption of spherical symmetry.
Since the radial velocity dispersion also measures the quality of fit how well the local flow is captured by the various dynamical models \citep{car2026}, the latter can be easily compared with each other. 
Dynamical models of local cosmological expansion around an attractor with a spherically symmetric picture have been considered by various authors, among others, \cite{pei2006,pei2008,tee2010,pen2014,pen2017,bau2019,bau2020,pop2021,pop2022,ben2025a}. }

The practical possibility of applying this method to estimate the total mass of the LG of galaxies emerged with the measurement of highly accurate galaxy distances using the Tip-of-the-Red-Giant-Branch (TRGB) luminosity on the Hubble Space Telescope \citep{kar2002,tee2005,kar2006}. 
Based on distance and radial velocity data for 30 neighbouring galaxies around the LG out to \revision{3}~Mpc, it was shown that the local Hubble flow has a low radial velocity dispersion of $\sigma_\mathrm{v}=25$~km/s, and the radius of the zero-velocity surface is $r_0=(0.96\pm0.03)$~Mpc, corresponding to a total group mass $M=(1.9\pm0.2) \cdot 10^{12} M_{\odot}$ \citep{kar2009}.

In this work, we add new observations and refined measurements to the  Updated Nearby Galaxy Catalog (UNGC), \citet{kar2013}\footnote{http://www.sao.ru/lv/lvgdb} and map the phase-space of the LG and its surrounding volume within 5~Mpc distance to greater precision. 
\revision{We systematically compare the results of \cite{pei2008, kar2009,pen2014, kas2018} and \cite{mak2025a} with ours obtained using the new dataset. 
To do so, we rely on the minor and major infall models developed in \cite{kar2006} and detailed in \cite{wag2025} and their projection biases on the LG mass studied in \cite{ben2025} and \cite{car2026}. 
In contrast to the previous works employing heuristic fitting functions to approximate the Hubble flow, we employ a closed-form analytic model of a spherically symmetric Hubble flow according to \cite{bau2020}, as is benchmarked in more detail in \cite{car2026}. 
We also extend the Hubble flow model similarly to \cite{tul2008} to  constrain a possible bulk flow velocity.}

\revision{We investigate correlations of intrinsic properties of galaxies and their dynamics within the Hubble flow, which connects to the prior works of \cite{tey2012} that linked intrinsic properties and galaxy dynamics via a statistical comparison to simulations, and to \cite{kar2015} that collected a statistics of properties for 35 field galaxies.}

\revision{Complementary to \cite{wem2026}, we relate the geometry of the LG and the transition to its environment to the kinematics of its members in one homogeneous dataset of observables.
The methodology is the same as already used for the M81-group \cite{wag2026} and the results extend the single-point geometric characterisation by \cite{neu2020} at 8~Mpc distance from the LG and the plane directions given by \cite{lib2015} into a characterisation over radial distance from the LG barycentre out to 5~Mpc distance.
}

This paper is organized as follows: Section~\ref{sec:data} describes the galaxy sample dataset, gives our chosen transformation into the LG frame of rest, and introduces the minor and major infall models again as approximations to the radial infall of a galaxy onto its main attractor. 
Section~\ref{sec:embedding} discusses the orientation of the LG within the Local Volume and analyses the morphology of the LG with increasing radius of the volume around it from 0.5~Mpc out to 5~Mpc. 
Section~\ref{sec:hubble_flow_fit} performs the Hubble Flow fit, interprets the results obtained, and contains an analysis of possible selection effects from the properties of the individual galaxies. 
Finally, Section~\ref{sec:discussion} discusses the results in the context of related, previous works.
Additionally, an appendix is added to make our dataset publicly available and to show three-dimensional visualisations of the dataset and the results for a better understanding. 

We employ a notation similar to \cite{tul2015a}.
Three-dimensional vectors are denoted by small bold font letters like a position $\boldsymbol{x}$ and their amplitude by small normal font letters, $x$.
Two-dimensional vectors (projections on the sky) are denoted by capital letters, like $\boldsymbol{X}$, and their amplitude by capital normal font letters, $X$. 
For the infall models, the positive radial direction and velocity are defined \revision{\emph{away from}} the barycentre, such that the amplitudes can be positive or negative depending on their direction. 
Absolute values, in contrast to amplitudes, are denoted by $\left| \cdot \right|$ and are always positive.

\section{The Most Complete Galaxy Sample To Date}
\label{sec:data}

\subsection{Observations}
\label{sec:observations}

\begin{figure*}
\center{
\includegraphics[width=0.38\textwidth]{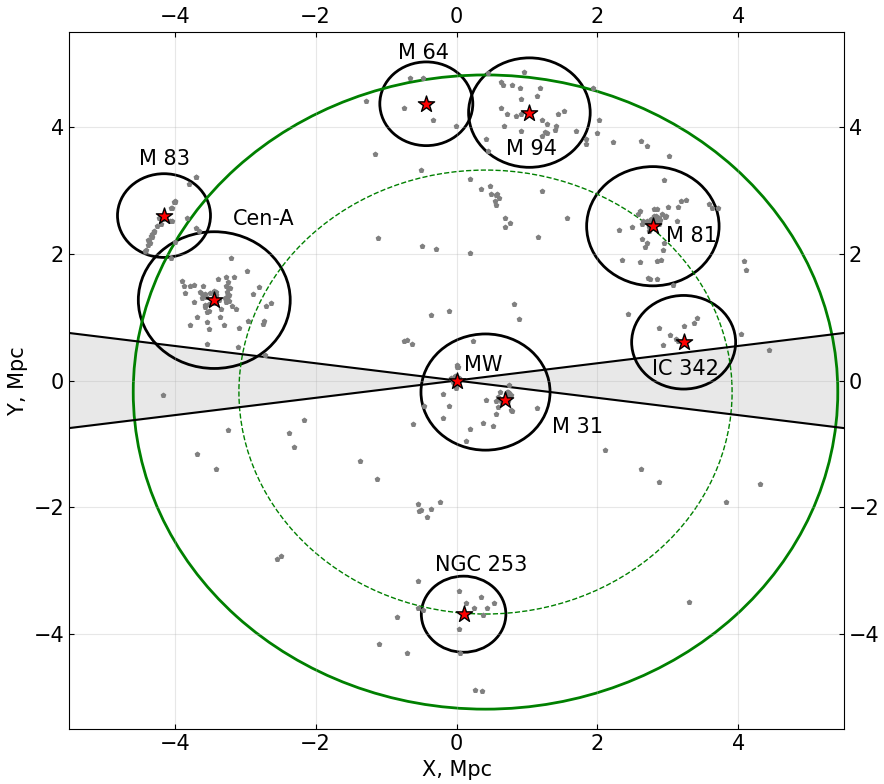}
\includegraphics[width=0.38\textwidth]{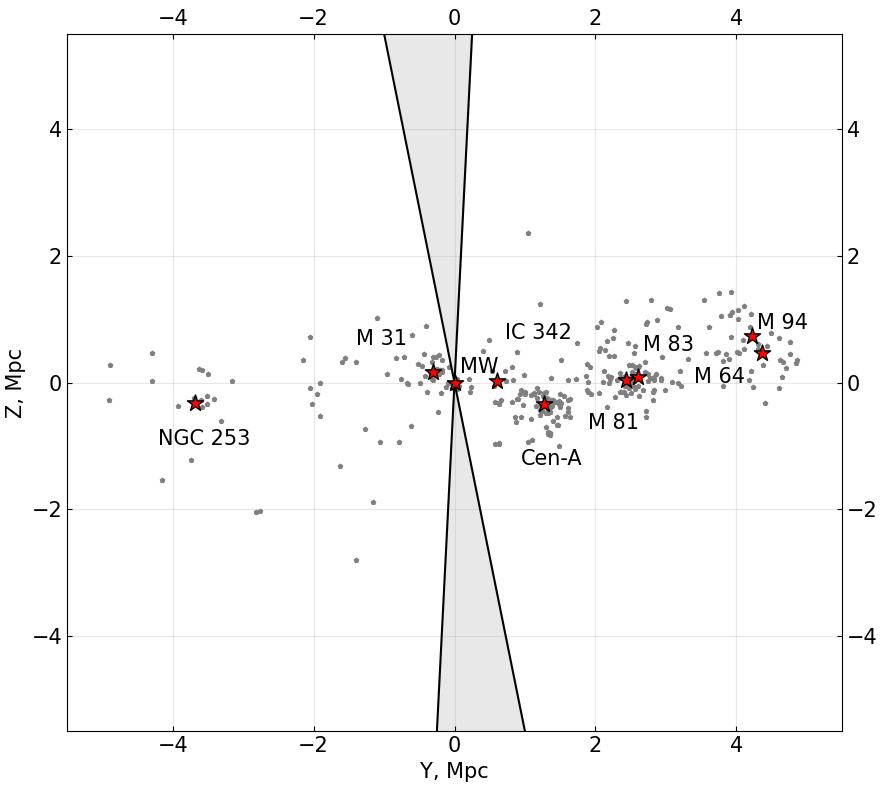}
}
\caption{The distribution of galaxies within 5~Mpc of the Local Group barycentre in supergalactic Cartesian coordinates. Massive Milky Way-like galaxies are marked with red stars; circles around them correspond to the projected radius of the zero-velocity sphere $R_0$. Ultra-faint dwarf galaxies with luminosity $\log(L_K/L_{\odot}) <6$ are not shown. The grey wedge is the zone of high Galactic extinction.}
\label{fig:data}
\end{figure*}

In the Local Volume with a radius of 5~Mpc around the Milky Way (MW), there are 482 galaxies, most of which are dwarf systems. Among them, eight massive galaxies have $K$-band luminosities $\log(L_K/L_{\odot})\geq 10.5$, comparable to the luminosity of the MW. About half of the dwarf galaxies are associated with these eight ``host'' galaxies \revision{and the MW}. 
The distribution of galaxies with $\mathrm{log}(L_K /L_\odot) \ge 6$ within 5~Mpc distance from the Local Group's centre is shown in Fig.~\ref{fig:data} in the supergalactic $SGX$-$SGY$ and $SGX$-$SGZ$ planes with supergalactic Cartesian coordinates $SGX$, $SGY$ and $SGX$, $SGZ$, respectively. 
Low-luminosity galaxies are shown with grey symbols, while MW-like galaxies are denoted by red asterisks. 
Circles around them indicate the radius of the zero-velocity sphere, $r_0$, which is approximately equal to three virial radii, $3~r_\mathrm{vir}$ \citep{tul2015b}. 

Data on \revision{all nine} host galaxies are presented in Table~\ref{tab:host_galaxies}. 
Its columns contain: 
(1) the host galaxy's name; 
(2) its distance from the MW in Mpc; 
(3) its number of gravitationally bound satellites with known radial velocities; 
(4) the radial velocity dispersion of all satellites from (3), $\sigma_\mathrm{v}$, in km/s; 
(5) its total (``projected'') mass of the group, $M_\mathrm{p}$, in $10^{12}~M_{\odot}$ from \citet{kar2021}.
The projected mass of the host galaxies was determined according to \cite{bah1981}
\begin{equation}
 M_\mathrm{p}=\frac{16}{\pi} \frac{\langle \Delta v^2 R_\mathrm{p}\rangle}{G} \;,
 \label{eq:projected_mass}
\end{equation}
in which $G$ is the Gravitational Constant, $\Delta v$ the difference in radial velocities, and $R_\mathrm{p}$ the projected separations of satellites relative to the host galaxy. 
The prefactor on the right-hand side emerges from assuming a random orientation of their orbits with a mean eccentricity $\langle e^2\rangle=1/2$, as \revision{supported} by simulations~\citep{Huang:2026cin}. 
(6) the virial radius projected on the sky, $R_\mathrm{vir}$, which is approximated as the second turnaround radius of its halo projected on the sky, $R_\mathrm{2t}$, as defined according to \citet{kou2017}: 
\begin{align}
R_\mathrm{2t} &\approx 215~\left(\tfrac{M_\mathrm{vir}}{10^{12}~M_{\odot}}\right)^{1/3}~\mathrm{kpc} \approx 215~\left(\tfrac{M_\mathrm{p}}{10^{12}~M_{\odot}}\right)^{1/3}~\mathrm{kpc} \;.
\label{eq:r_vir}
\end{align}
As noted in the paper \cite{tul2015a}, the second three-dimensional turnaround radius is obtained by $r_\mathrm{2t} = \sqrt{3/2}~R_\mathrm{2t}$.
It is also known as the splashback radius \citep{die2020,gab2025}, which, in turn, is linked to the radius at which the halo density is equal to 200 times the critical density, $r_{200}$, through $r_\mathrm{2t} \approx 1.33~r_{200}$. In the last step, we assumed that the virial mass, $M_\mathrm{vir}$, can be approximated by the projected mass, $M_\mathrm{p}$, as detailed in \cite{bah1981}.

Our sample is ca.~90\% complete to $\log(L_K/L_{\odot}) = 7$ and about 75\% complete to $\log(L_K/L_{\odot}) = 6$.
We excluded 131 ultra-faint dwarfs with luminosities $\log(L_K/L_{\odot}) < 6$ from our analysis to mitigate the effect of observational selection of galaxies based on their distances from the observer.
Most of these galaxies are concentrated inside the Local Group and only crowd the centre of the plots. 

Among the 351 galaxies presented in Fig.~\ref{fig:data}, 265 have accurate TRGB-based distances with 5\% uncertainties. 
For the remaining, mostly the faintest, dwarf galaxies, uncertainties in the distance measurements reach $\sim25-30$\%. 
As seen from the right panel of Fig.~\ref{fig:data}, the population of the Local Volume forms a very flat structure, the Local Sheet, with a typical vertical scatter of $\langle \left|\Delta SGZ\right|\rangle\sim 1$~Mpc that can be read off Fig.~\ref{fig:data}.

\citet{mcc2014} noted that 7 MW-like galaxies in the vicinity of the LG form a quasi-ring structure with a radius of about 4~Mpc, named 
the ``Council of Giants''. 
Given a typical projected radius for the zero-velocity sphere of $R_0\sim0.8$~Mpc for these giants, the region within a distance of $\sim3$~Mpc around the centre of the LG can be considered free from a strong gravitational influence of neighbouring groups. 
For the analysis of the local Hubble flow, we took perturbations from other less massive neighbours into account and selected only isolated galaxies with a ``tidal index'' $\Theta_1 \lesssim 0$, implying that the galaxies considered are freely floating and not bound to their most disturbing neighbour, called ``main disturber'' (MD). 
Here
\begin{equation}
\Theta_1= \max \left\{ \log \left( \frac{M_n}{d^3_{jn}} \right) \right\} +C_\Theta \;, \quad n=1,2, \ldots N    
\label{eq:theta_1}
\end{equation}
determines, among the neighbours of galaxy $j$, its MD with mass $M_n$ and spatial distance $d_{jn}$, which produces the greatest density contrast or, equivalently, the greatest tidal force $F_n\sim M_n/d^3_{jn}$. 
The constant $C_\Theta$ is chosen such that for $\Theta_1=0$, galaxy $j$ is located on the zero-velocity sphere relative to its MD \citep{kar2013}.

Listed in Table~\ref{tab:bigtable}, our sample of isolated nearby galaxies out to 3.5~Mpc from the LG barycenter includes 42 objects with accurate TRGB-based distances, $d$, and heliocentric radial velocities, $v_\mathrm{h}$. 
Besides these, separated by a horizontal bar, there are five isolated dwarf galaxies in the nearby volume: Sculptor~A (1.35~Mpc), Sculptor~B (2.49~Mpc), Tucana~B (1.41~Mpc), DoI (3.31~Mpc) and Hydrus~A (3.39~Mpc) with measured TRGB-based distances but still without observations for $v_\mathrm{h}$. 
We also list five nearby isolated dwarf galaxies at the end of the table: SMDG\,0956+82, Dw\,1558+67, Dw\,1559+46, Dw\,1645+46 and Dw\,1907+63 having measured radial velocities, but their distances are estimated by other distance measures than TRGB and thus subject to a large uncertainty. 

Comparing the dataset with the one in \cite{pen2014}, only 7 out of 33 galaxies from \cite{pen2014} are not contained in our dataset. 
Andromeda~XVIII, Antlia, HIZSS~3[A]+[B], ESO~294-010, NGC\,300, and NGC\,4163 are not unbound but bound objects. 
The 35 unbound galaxies used in \cite{kas2018} are all contained in our extended dataset.

The columns of the table contain: 
(1) the galaxy name, as designated in the UNGC catalog \citep{kar2013}; 
(2,3) equatorial coordinates (J2000.0); 
(4) the galaxy distance from the MW and its error; 
(5) the heliocentric line-of-sight velocity and its error; 
(6) tidal index, Eq.~\eqref{eq:theta_1}, characterising the degree of isolation of the galaxy; 
(7) name of the Main Disturber (MD), exerting the maximum gravitational influence on the galaxy; 
(8) specific star formation rate $P=\log(r_\mathrm{SFR} T/M_*)$ depending on the star formation rate $r_\mathrm{SFR}$ and the scale of the cosmic age $T = 13.8$~Gyr. 
The stellar mass of the galaxy scaled by a solar mass is expressed through its $K$-band luminosity as $M^*/M_{\odot}=0.6 L_K/L_{\odot}$, \citep{lel2016}; 
(9) the gas-to-stellar mass ratio, $\log(M_\mathrm{g}/M^*)$, in which $M_\mathrm{g}=1.3 M_{\rm HI}$ is expressed in terms of the neutral hydrogen mass $M_{\rm HI}$.
The factor 1.3 accounts for the contribution of heavier elements to the mass; 
The table notes provide references for the sources of the
distance and velocity observations in columns (10) and (11).

At larger distances from the MW, Table~\ref{tab:bigtable2} lists 41 unbound galaxies between 3.5 and \revision{5.0}~Mpc \revision{from the LG barycentre}.  
Five of them, separated by the horizontal line have distance observations subject to larger error bars than the others because they are not based on TRGB.
The columns are the same as for Table~\ref{tab:bigtable} without the specific star formation rate and the gas-to-stellar mass ratio.

\subsection{Transformation into the LG Frame}
\label{sec:transformation}

\subsubsection{Choice of the LG barycentre}
\label{sec:barycentre}

To determine the Hubble flow around the LG, we need to transform the heliocentric velocities of the galaxies into velocities relative to the LG barycentre.
%
%
As it is known, the LG is a binary structure consisting of two subgroups around the MW and M\,31 that approach each other with a mutual velocity of $\revision{(-109.3\pm4.4)}$~km/s as seen from the centre of the MW frame of rest \revision{\citep{van2012}}. 
The position of the LG barycentre is determined primarily by the ratio of the total masses of the MW and M\,31 which still shows a large variation between different methods to constrain this ratio using complementary datasets and underlying assumptions:
The $K$-band luminosity is almost the same for both galaxies $\log L_K(M_\mathrm{MW})=10.7$ and $\log L_K(M_\mathrm{M31})=10.73$, which hints at a similar content of stellar mass and a mass ratio close to unity at radii where stars dominate.
We obtain for the distance from the so-estimated barycentre to the MW $d_\mathrm{c}=(0.40\pm0.11)$~Mpc, assuming 20\% uncertainty in the measurements of the $L_K$.
As the stellar-mass-to-$K$-band-luminosity slightly increases with a galaxy's bulge-to-disk ratio and M\,31 is known to have a slightly larger bulge-to-disk ratio than the MW, the small difference in the $K$-band luminosities is explained.
Constraining the mass ratio to radii where the gas constitutes the dominating part, the MW has a larger gas-to-stellar-mass ratio than M\,31, so that the mass ratio of MW and M\,31 based on the total baryonic mass (gas plus stars) may exceed unity. 

Yet, surprisingly, when determining the projected mass, also called orbital mass, of the MW and M\,31 from the dynamics of their gravitationally bound satellites, \citet{kar2021} obtained the much lower mass ratio $M_{\rm MW}/M_{\rm M31}=0.69$, placing the LG barycentre closer to M\,31 at $d_\mathrm{c}=0.46$~Mpc from the MW. 
This value coincides with the one obtained in \cite{mak2025b} that used a modified projected mass estimator, yet, arrived at the same mass ratio. 
Notably, \cite{mak2025b} found that excluding Leo\,I in the mass estimate for the MW decreases the mass of the MW, such that the mass ratio drops to $M_{\rm MW}/M_{\rm M31}=0.51$, which puts the LG barycentre at $d_\mathrm{c}=0.52$~Mpc from the MW. 
Hence, M\,31 must contain more dark matter than MW to reach these mass ratios, if the orbits of the satellite galaxies are modelled correctly. 

A complementary mass ratio estimate can be obtained by finding the barycentre at which the radial velocity dispersion surrounding the LG is minimal. 
This approach relies on the idea that the galaxies in the Hubble flow enclose a LG mass that can effectively be described by a point mass.
It determines the barycentre as the location where the radial infall velocities of the unbound galaxies are isotropised. 
While the LG as a binary system does not have an isotropic distribution of bound satellite galaxies, the system as a whole as seen from the outside beyond its zero-velocity surface can still be modelled as a spherically symmetric configuration to a good approximation \citep{pen2017}. 
Not relying on a specific internal geometry and galaxy member dynamics, this external method is assumed to be more robust, which is why we also adapt its resulting LG barycentre and mass ratio. 
As shown in \citet{pen2014} by simulated groups with similar observables as the LG, the Hubble flow fit is expected to yield an unbiased estimate of the barycentre, irrespective of the dumb-bell like configuration of the LG.

\cite{pen2014} use galaxies between 0.8 to 3.0~Mpc around the LG to obtain $M_{\rm MW}/M_{\rm M31}=0.54$ with upper and lower 1-$\sigma$ error bars of $+0.23$ and $-0.17$, respectively. 
According to estimates by \citet{kas2018} using galaxies at distances between 0.7-3.0~Mpc from the LG barycentre, the latter is located at $d_\mathrm{c}=(0.43\pm0.04)$~Mpc from the MW in the direction to M\,31, which implies a mass ratio of $M_{\rm MW}/M_{\rm M31}=0.80\pm0.18$. 
The different, but consistent approach by \citet{mak2025a} yields $M_{\rm MW}/M_{\rm M31}=0.74\pm0.10$ and is obtained by minimising the spread in the estimated LG mass from Hubble flow fits to seven galaxies individually.
For this mass ratio, the barycentre position is at a distance of $d_\mathrm{c}=(0.45\pm0.03)$~Mpc from the MW in the direction to M\,31. 

We choose to use the LG barycentre obtained from minimising the radial velocity dispersion around the Hubble flow in \cite{kas2018}, $d_\mathrm{c}=(0.43\pm0.04)$~Mpc, because we aim to anchor the analysis of the Hubble flow fit at the LG barycentre that isotropises the unbound galaxies. However, \revision{we will analyse the impact of a varying barycentre below.}

\subsubsection{Choice of observers' frame}
\label{sec:choice_observers_frame}

After choosing the LG barycentre, we need to transform the observations into an observers' frame which \revision{is co-moving to the LG}, as systematically investigated in \cite{wag2026} \revision{and theoretically derived in \cite{car2026}}.
For the case of the LG, this frame is the Galactocentric frame.
To transform the observations into that frame, we apply the same transformation as already employed in \cite{mak2025a}. 
The centre of the Milky Way is thus at a distance of $d_\mathrm{Sgr*} = 8.249$~kpc from the Sun. The Sun's velocity with respect to the centre is $v_\odot  = (9.5,250.7,8.56)$~km/s in Galactic Cartesian coordinates. 

The systematic uncertainty in $d_\mathrm{Sgr*}$ is \revision{0.045~kpc} and exceeds the statistical one of \revision{0.009~kpc} by a factor of five \revision{\citep{mak2025a}}. 
Both are \revision{orders} of magnitude smaller than the uncertainties in distance measurements in our observations and
therefore negligible (see Tables~\ref{tab:bigtable} and \ref{tab:bigtable2}).
For the uncertainties on $v_\odot$, \cite{akh2024} does not provide specific values, which is why we employ conservative uncertainties of $\Delta v_\odot = (1.0,10.0,1.0)$~km/s using \cite{sch2012} as a guidance. 

The distance of a galaxy~$g$ as measured in the Galactocentric frame from the LG barycentre is expressed as
\begin{equation}
d^2_{\mathrm{c}g} = d_\mathrm{c}^2 + d_g^2 -2 d_\mathrm{c} \, d_g \, \cos \theta_{\mathrm{c}g} \;,   
\label{eq:dist}
\end{equation}
in which the angle between the LG barycentre and galaxy~$g$ is
\begin{equation*}
\cos\theta_{\mathrm{c}g}=\sin b_g \sin b_\mathrm{c}+\cos b_g \cos b_\mathrm{c} \cos(l_g - l_\mathrm{c}) \;,     
\end{equation*}
and the angular coordinates of the galaxy~$g$ and the LG barycentre (i.e.~the direction towards M\,31; $l_\mathrm{c}=121.2^\circ$ and $b_\mathrm{c}=-21.6^\circ$) are given in the Galactic coordinate system.

\subsubsection{Infall models}
\label{sec:infall_models}

\begin{figure}
\center{\includegraphics[width=0.32\textwidth]{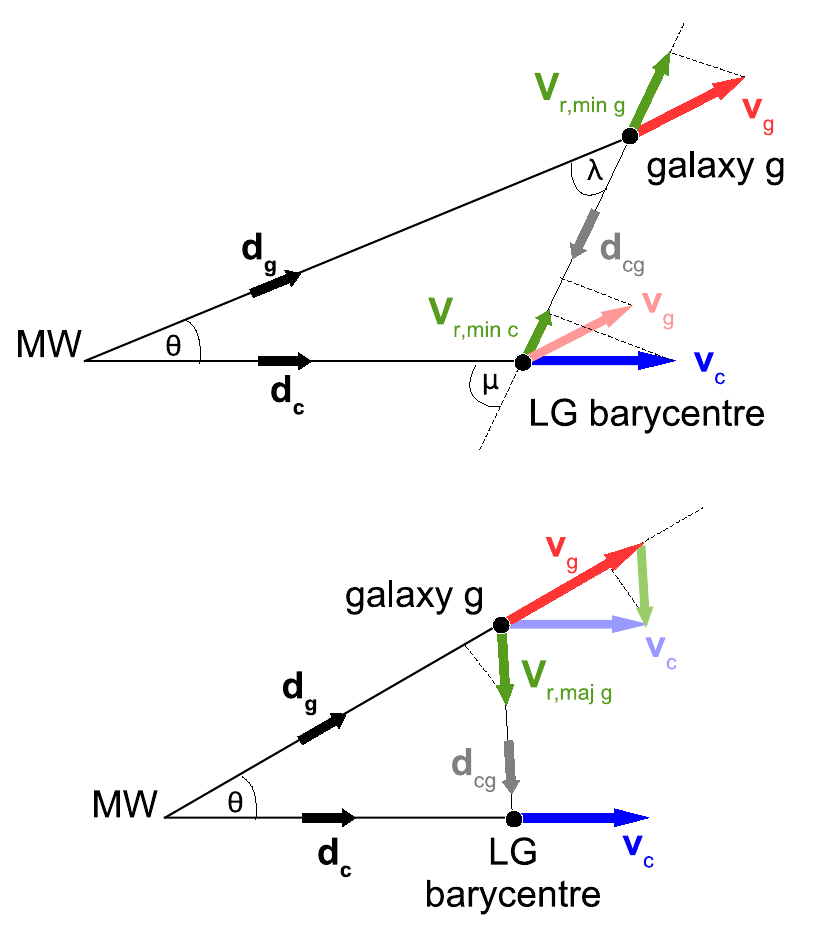}}
\caption{Schematic of the minor and major infall models (top and bottom panel, respectively). The observers' position is assumed to be the centre of the Milky Way. Distances to a galaxy~$g$ and the Local Group barycentre define the positive directions of the corresponding line-of-sight velocity vectors (marked by red and blue arrows for the galaxy and the Local Group barycentre, respectively). For the minor infall model, the two infall model velocities for the galaxy and the Local Group barycentre are shown (green arrows in the upper panel). For the major infall model, only the infall model velocity for the galaxy on to the Local Group barycentre is shown (green arrow in the lower panel).}
\label{fig:infall_models}
\end{figure}

The transition from the Galactocentric to the LG barycentre frame requires knowledge of tangential velocities of galaxies, which remain unknown for now. 
Therefore, following \citet{kas2018} and \cite{wag2025}, we use the ``minor infall" and ``major infall" models, illustrated in Fig.~\ref{fig:infall_models}.
As stated in Sect.~\ref{sec:barycentre}, the LG barycentre used in this work is located at $\left(l_\mathrm{c}=121.2^\circ, b_\mathrm{c}=-21.6^\circ, d_\mathrm{c}=(0.43\pm0.04)~\mbox{Mpc}\right)$ with a velocity of $v_{\mathrm{c}}=(-257\pm 9)~\mbox{km}/\mbox{s} $ in Galactic coordinates. 
The distance and velocity of the barycentre as expressed in the Galactocentric frame correspond to $d_\mathrm{c}$ as stated within the uncertainty bound and the radial infall velocity towards the MW amounts to $v_\mathrm{c} = (-64\pm 9)~\mbox{km}/\mbox{s}$. 

The minor infall model assumes negligible transverse velocities for the LG barycentre and the galaxy~$g$, i.e.~$v_{\perp\mathrm{c}} = v_{\perp g} = 0$. The radial infall velocity for galaxy~$g$ to the barycentre~$c$ is 
\begin{align}  
v_{\mathrm{r,min}} &\equiv v_g \cos \lambda - v_\mathrm{c} \cos \mu \label{eq:v_min_angles} \\
&= \frac{v_{\mathrm{c}} {d}_{\mathrm{c}} + v_g  {d}_g - \cos \theta_{\mathrm{c}g}  ( v_g  {d}_{\mathrm{c}} + v_\mathrm{c} {d}_{g} )}{d_{\mathrm{c}g}} \;.  
\label{eq:v_min}  
\end{align}  
In the last step, we used $\mu = \lambda + \theta$, as can be read from the top-panel of Fig.~\ref{fig:infall_models}. 
Signs are defined such that $v_{\mathrm{r,min}}$ is positive in the direction \revision{away from} the barycentre. 
Calculating $v_\mathrm{r,min}$ from Eq.~\eqref{eq:v_min} is easily performed by inserting the observations that have been transformed into the Galactocentric frame as detailed in Section~\ref{sec:choice_observers_frame}.

The major infall model assumes a zero transverse velocity component for the barycentre and a negligible tangential velocity component of a galaxy~$g$, i.e.~$v_{\perp \mathrm{c}} = v_{\mathrm{t}} = 0$. 
The radial infall velocity in this model is
\begin{align}  
v_{\mathrm{r,maj}} &\equiv \frac{v_{g} - v_\mathrm{c} \cos\theta}{\cos\lambda} \\ &= \frac{d_{\mathrm{c}g} \left(v_g - v_\mathrm{c} \cos \theta_{\mathrm{c}g} \right)}{d_g - d_\mathrm{c} \cos \theta_{\mathrm{c}g}} \;. 
\label{eq:v_maj}  
\end{align}  
Again, $v_{\mathrm{r,maj}}$ is positive in the direction \revision{away from} the LG barycentre and inserting data as observed from the Galactocentric frame into Eq.~\eqref{eq:v_maj} easily determines the major infall velocity. 

\begin{figure*}
\centering
\includegraphics[width=0.35\textwidth]{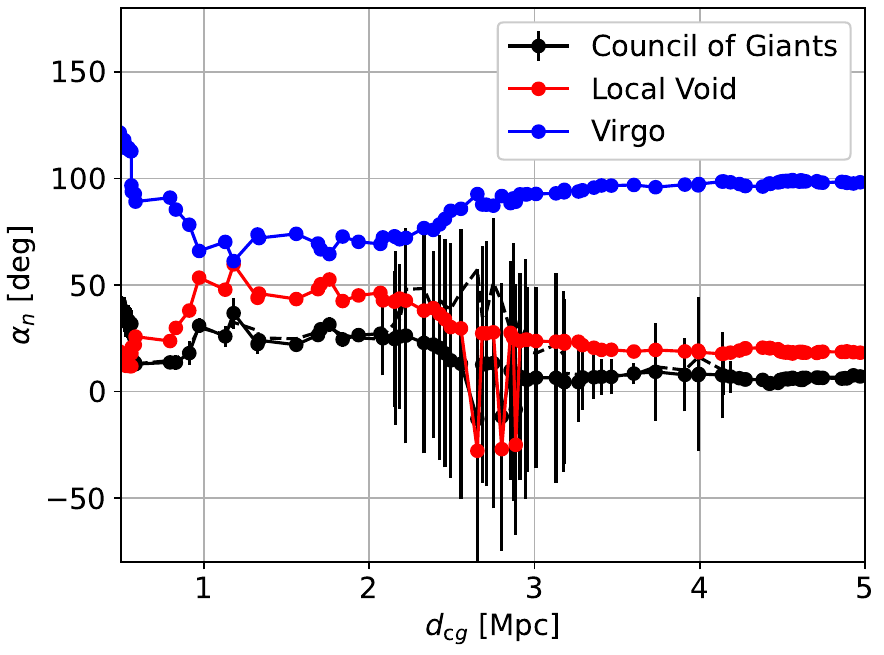} 
\includegraphics[width=0.35\textwidth]{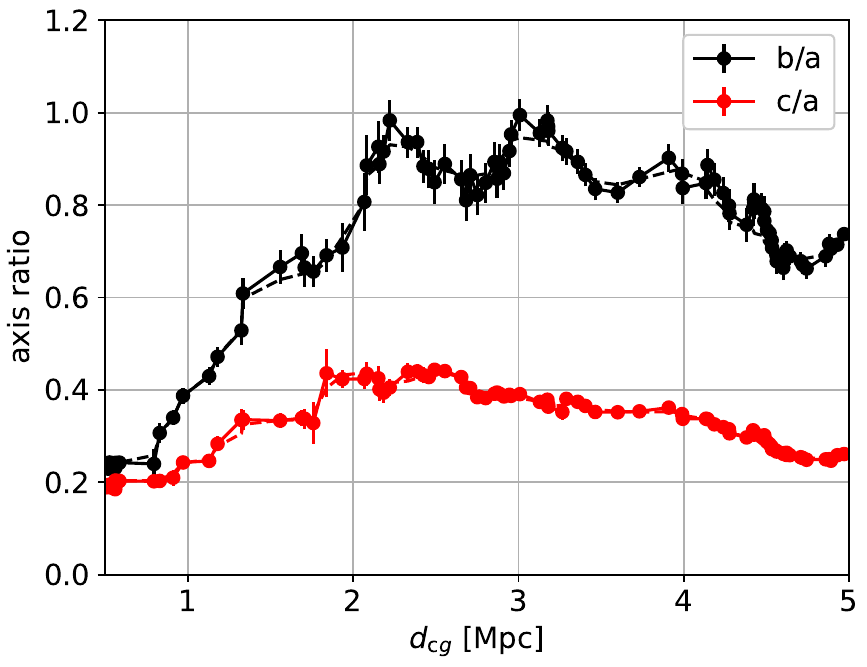}
\caption{Left: Orientation angle $\alpha_n$ between the normal direction (eigenvector of the smallest eigenvalue in a Singular Value Decomposition) of the spatial galaxy configuration enclosed in a sphere with maximum radius $d_{\mathrm{c}g}$ and the normal direction of the Council of Giants (black), and the direction towards the Local Void (red), and the direction towards Virgo (blue). Right: Axis ratios of the spatial galaxy configuration enclosed in a sphere with maximum radius $d_{\mathrm{c}g}$ in terms of the ratios of the second largest to the largest singular value, $b/a$, and the smallest to the largest singular value, $c/a$. Dashed lines indicate the mean of 10,000 samples used to generate the error bars.} 
\label{fig:geometry_evaluation}
\end{figure*}

Applying the infall models to bound subhalos of massive halos in the Illustris~3 \citep{wag2025} and the Illustris~TNG simulations \citep{ben2025}, it was discovered that deviations between the true radial infall velocity and the minor and major infall models can be large. \cite{wag2025} and \cite{ben2025} showed that the minor and major infall models only yield radial velocity dispersions that are under- and over-estimating the true radial velocity dispersion on a statistical basis. 
For the Hubble flow, it does not seem to hold, given the preliminary results of \cite{ben2025}, requiring more systematic tests.

To determine confidence bounds on all inferred relative distances and infall velocities, we first use a linear propagation of errors in each step from the heliocentric reference frame to the Galactocentric one and from the latter to the infall models. 
Complementary to this approach we assume Gaussian distributions of uncertainties for all observed heliocentric distances and velocities, as well as for the barycentre position and velocity and for the transformation velocity $v_\odot$. 
Then we draw 10,000 samples from these distributions and propagate these sampled datasets through the infall models. 
We find that the mean infall velocities of the 10,000 samples deviate by less than 3~km/s (minor infall) and 6~km/s (major infall) from those infall velocities obtained by the observables.
The error bars as obtained by the standard deviation from the mean infall velocities are smaller than those of the linear error propagation approach for all 78 unbound galaxies with TRGB-based distances in the LG's environment. 
We use them as error bars in the following.

\section{Embedding and orientation into the environment}
\label{sec:embedding}

In total, the ca.~90\% complete census of our Local Volume within 5~Mpc distance from the LG's barycentre contains the three-dimensional positions of 110 galaxies attributed to the LG within its turnaround radius as listed in \cite{mak2025b}, including the MW and M\,31, and 93 unbound galaxies that may belong to the LG's Hubble flow, as listed in the appendices.
83 of the unbound galaxies have TRGB-based distances and we restrict the following analysis to those objects.

\revision{Using the same method as in} \cite{wag2026}, we investigate the geometrical structure of the LG and its surroundings. To do so, we determine the directions of largest, medium, and least variation of a volume of galaxies enclosed in a radius $d_\mathrm{max}$ once from the LG's barycentre and once from the mean location of all galaxy positions. A comparison between the results centred around these two locations tests their robustness and detects grave outliers that heavily impact the mean location.

A Singular Value Decomposition (SVD) determines these directions as well as their amplitude of variance, defined as the principal axes of the SVD-ellipsoid, $a,b,c$ ($a \ge b \ge c$). 
In order to obtain confidence bounds on the derived characteristics, we repeat the sampling approach detailed in Section~\ref{sec:infall_models}, restricted to the positional information. 
As the sampling includes varying distances to the galaxies and to the LG barycentre, the error bars on dependent quantities derived from the sampling implicitly incorporate the relative positional uncertainties as well. 

The unit vector normal to the two largest principal axes is assumed to be the orientation of the volume, $\boldsymbol{n}$, and it encloses an angle denoted by $\alpha_n$ with respect to the orientation of the Council of Giants (see Table~\ref{tab:host_galaxies} for their members). 
Fig.~\ref{fig:geometry_evaluation} (left) shows the resulting evolution of $\alpha_n$ from 0.5~Mpc distance to the LG barycentre to the outmost Hubble flow galaxy (black lines and data points). 
The error bars are obtained from 10,000 samples and the dashed line indicates the mean value of all samples. 

As can be observed from the plot, the orientation angle with respect to the Council of Giants is about 44$^\circ$ at 0.5~Mpc.
At increasing distances, the spatial configuration of the galaxies aligns more with the Council of Giants and, given the relatively large confidence bounds between 2-3~Mpc, even aligns with it.
For comparison, we also show the alignments with respect to the Local Void (red line and data points), with a directional vector of $\boldsymbol{n} = (-0.205, -0.433, 0.866)$ in supergalactic coordinates and Virgo (blue line and data points), with a directional vector of $\boldsymbol{n} = (-0.208, 0.978, -0.0356)$ in supergalactic coordinates, as listed in \cite{lib2015}. 
We leave out the errorbars for clarity of the plot and read off that the orientation of the LG and its surroundings align to the close neighbouring Council of Giants. 
Yet, the alignment to the Local Void becomes comparable to the Council of Giants beyond 3~Mpc.
At the same time, the orientation of the volume is almost orthogonal to the Virgo Cluster.
Hence, the Local Volume with a radius of 5~Mpc seems to be subject to larger-scale ordering effects at the scale of 20-50~Mpc. 
Our analysis thus extends the results of \cite{lib2015} to larger volumes around the LG barycentre, as we find that the orientation of the outer Hubble flow (galaxies in Table~\ref{tab:bigtable2}) is aligning equally well with the direction towards the Local Void as did the satellite planes considered in \cite{lib2015}. 
Similarly, we find that the LG's Hubble flow is relatively co-planar towards the direction of the filament towards Virgo. 

The increase in the error bars beyond 2~Mpc is explained by the large uncertainties in the measurements of a few galaxies that affect the entire vicinity. 
Increasing the precision for those galaxies will allow us to investigate clear changes in the orientation to mark the end of the LG's Hubble flow and the transition into the Council of Giants.
From the measurements alone, we read off that the changes in the orientation become smoother beyond 2.0~Mpc, except for three abrupt changes in the orientation to $\alpha_n<0^\circ$ that occur when including UGC\, 8508, Hedgehog, and DoI into the sample. 
Yet, as Fig.~\ref{fig:geometry_evaluation} (left) shows, the change is still within the large confidence bounds.

Comparing the $\alpha_n$ for the LG barycentre and the mean location of all galaxies within a volume of radius $d_\mathrm{max}>1$~Mpc, we find that the $\alpha_n$ differs only beyond the 1-$\sigma$ confidence bounds when including [KK2000]03, the galaxy with only upper bounds on $P$ and $\log(M_\mathrm{gas}/M_\star)$ that are the smallest values in Table~\ref{tab:bigtable}.

To characterise the sphericity of the volume, we determine the axis ratios of the principal axes of the SVD-ellipsoid, $b/a$ and $c/a$.
A perfect line would have $a >0$ and $b/a=c/a=0$, a perfect plane would show $c/a=0$ and $b/a >0$, while a perfect sphere would have $b/a=c/a=1$. 

Fig.~\ref{fig:geometry_evaluation} (right) shows the axis ratios started at a volume with radius 0.5~Mpc around the LG barycentre out to 5~Mpc. 
At 0.5~Mpc, the geometry resembles a cylinder, as there is only one direction of largest variance given by the direction corresponding to the largest singular value. 
\revision{This result is supported by the dumb-bell shape of the LG out to 0.5~Mpc, qualitatively described in~\cite{mak2025a}.}
For increasing distances, the geometry becomes more planar, \revision{then} three-dimensional, as the second largest singular value steeply increases towards a ratio of $b/a=1$ and the smallest singular value almost reaches $c/a=0.45$.  
Beyond 3~Mpc, we see an almost monotonic decline of the smallest axis, while the second axis decreases as well, however less monotonically.
\revision{In comparison, \cite{neu2020} calculates a single set of axis ratios at 8~Mpc distance from the LG, using three different estimators that all robustly yielded $b/a\approx 0.79$ and $c/a\approx 0.16$.
\cite{wem2026} support these values by calculating the axis ratios in two shells, one between 2~Mpc and 4~Mpc and between 4~Mpc and 8~Mpc in their constrained simulations that represent the LG and its surroundings. They also find that $c/a$ is always smaller than 0.45. 
While a comparison to both prior works is not exact due to different estimators and radial ranges, our values are nevertheless consistent with them.}

A discontinuity in the plot for $b/a$ occurs due to a steep decrease of the axis ratio around 2.2~Mpc, followed by a plateau-like continuation, and an increase again around 3.0~Mpc. 
The effect is not visible in the $c/a$-plot. 
As discussed in \revision{Section~\ref{sec:characteristics_LG_HFF}}, there is a corresponding feature in the analysis of radial velocity dispersions around the Hubble flow \revision{which can be constrained to higher precision than from this spatial-configuration analysis}. 
\revision{Taking spatial and kinematical results together,} the maximum extent of the Hubble flow seems to be \revision{consistently} constrained.

\section{Hubble Flow Fit}
\label{sec:hubble_flow_fit}

\subsection{Velocity-distance relation}
\label{sec:velocity-distance_relation}

Following \cite{bau2019} and \cite{bau2020} which yield a
self-consistent description of a spherically symmetric structure
embedded in a Friedmann background cosmology, we fix the
background to be a $\Lambda$CDM model. For galaxies in the LG’s Hubble flow at distances $d_{\mathrm{c}g}$ larger than the virial radius $r_\mathrm{vir}$, we \revision{model} the LG as a mass\revision{, $M$,} contained within a \revision{spherical} volume of radius \revision{$r_\mathrm{enc}$}. This model is also called ``point model"\footnote{\revision{Using a small but finite volume to represent the point mass avoids mathematical issues occurring from using a $\delta$-distribution.}} in \cite{bau2020}. \revision{For galaxies with $d_{\mathrm{c}g} > 0.78$~Mpc from the LG barycentre, \cite{pen2014} showed that the impact of the dumb-bell shaped internal structure of the LG is negligible for the Hubble flow. Each tracer galaxy at radius $d_{\mathrm{c}g}$ from the LG barycentre represents a shell that probes its total enclosed mass, consisting of the total point mass in the centre, $M$, plus the mass in the annulus beyond $r_\mathrm{enc}$ that comes from the cosmic background matter density amounting to $4/3 \pi (d_{\mathrm{c}g}^3 - r_\mathrm{enc}^3)\rho_m $ with $\rho_m$ being the cosmic matter background density. 
Analogously to the density parameter of the background matter today, $\Omega_m = \rho_m/\rho_\mathrm{crit}$ with respect to the critical density of $\Lambda$CDM, $\rho_\mathrm{crit}$, we use $\Sigma_m(d_{\mathrm{c}g})$ as the total mass density parameter for the spherically collapsing structure, i.e. the LG and its Hubble flow depending on the distance to the barycentre, $d_{\mathrm{c}g}$.}

Then, for galaxies beyond the zero-velocity surface, $d_{\mathrm{c}g} > r_0$ and consequently $v_{\mathrm{c}g} > 0$, we can set up the relation for the age of the universe today, $t_0$, as obtained from $\Lambda$CDM, and the density parameters at $t_0$, $\Omega_\Lambda = 1 - \Omega_m$, as
$t_0 \sqrt{\Omega_\Lambda}H_0 = 2/3 \, \text{arcosh}\left(1/\sqrt{\Omega_m} \right)$.
The left-hand side is equally obtained from the Friedmann equation for the evolving, spherical overdensity, assuming that the age of the universe is the same for the overdensity and its embedding background. Thus, abbreviating $x\equiv r/d_{\mathrm{c}g}$ we arrive at the relation 
\begin{equation}
\frac23 \text{arcosh}\left(\frac{1}{\sqrt{\Omega_m}} \right) = \int_0^1 \mathrm{d}x \frac{\sqrt{x}}{\sqrt{x^3+(U_g-\alpha_g-1)x+\alpha_g}} \;,
\label{eq:hubble_flow}
\end{equation}
with \revision{$\alpha_g = \Sigma_m(d_{cg})/\Omega_\Lambda$} and $U_g \equiv v_{\mathrm{c}g}^2/\left(d_{\mathrm{c}g}^2 H_0^2 \Omega_\Lambda\right)$ which implicitly represents a Hubble flow fit: it connects the radial infall velocities $v_{\mathrm{c} g}$ and observed relative distances $d_{\mathrm{c}g}$ of galaxies in the Hubble flow to $H_0$ and the \revision{central} mass. 
\revision{The latter is obtained by requiring that all tracers have the same central total mass M. As our innermost tracer is at $d_\mathrm{min}=0.83$~Mpc, $M$ is thus the mass enclosed within this radius. Since the algorithm intrinsically fits for the excess mass $M_\mathrm{x}$ on top of the cosmic background density, the total mass is finally obtained via:
\begin{equation}
M \equiv M(d_\mathrm{min}) = M_\mathrm{x} + \dfrac{4\pi \, \Omega_m \, \rho_\mathrm{crit}}{3}  \, d_\mathrm{min}^3 = M_\mathrm{x} + 9.47 \times 10^{10} M_\odot \;,
\label{eq:mtot}
\end{equation} 
using the \cite{pla2020} cosmology.
With Eq.~(17) of \cite{bau2020} the total mass enclosed within the zero-velocity radius can be analogously determined as $M(r_0) = M + 4/3\pi(r_0^3-d_\mathrm{min}^3)\Omega_m\rho_\mathrm{crit}$.}
As detailed in \cite{bau2020}, galaxies with $r_\mathrm{vir} < d_{\mathrm{c}g} < r_0$ and $v_{\mathrm{c}g} < 0$ obey a similar implicit relation. 

Fixing $\Omega_\Lambda = 0.6889 \pm 0.0056$ as inferred in \cite{pla2020}, we insert the minor and major infall model velocities as approximations to the radial infall velocities $v_{\mathrm{c}g}$ and the independent TRGB-based distances for $d_{\mathrm{c} g}$.

\subsection{\revision{Bayesian fit implementation}}
\label{sec:Bayesian_fit}

We perform a fit to the observed velocity–distance data (using \revision{the affine-invariant ensemble sampler for Markov chain Monte Carlo \textsc{emcee} \citep{for2013}}, considering \revision{three} variants: a two-parameter fit, solving for $H_0$ and \revision{$M_\mathrm{x}$}, a three-parameter fit that also includes an intrinsic velocity dispersion $\sigma_\mathrm{is}$ as an additional degree of freedom, \revision{and a third fit, in which we fix $H_0=67.66$~km/s/Mpc according to \cite{pla2020}}. The \revision{general log-likelihood} to be minimised \revision{reads}
\begin{equation}
\revision{\ln \mathcal{L}(H_0, M_\mathrm{x},\sigma_\mathrm{is})  = -\frac12 \sum \limits_{\revision{g=1}}^{n_\mathrm{gal}} \left(\dfrac{(v_{\mathrm{c} g} - v^{(\rm{mo}d)}_{\mathrm{c} g} )^2}{s_g^2} + \ln (2\pi s_g^2)\right) \;,}
\label{eq:chi2}
\end{equation}
in which the infall velocities for all $n_\mathrm{gal}$ galaxies are denoted by $v_{\mathrm{c}g}$ and $v^{(\rm{mod})}_{\mathrm{c}g}\equiv v_{\mathrm{c}g}(H_0,\revision{M_\mathrm{x}},d_{\mathrm{c}g})$ given by Eq.~\eqref{eq:hubble_flow}.
The \revision{weights} $s_g^2 \equiv \Delta v_{\mathrm{c}g}^2 + \sigma_\mathrm{is}^2$ \revision{contain the uncertainties $\Delta v_{\mathrm{c}g}$, including the uncertainties in the velocity and the distance measurements as} determined from the sampling detailed in Section~\ref{sec:infall_models}. 
For the \revision{cases including an intrinsic velocity dispersion}, the denominator is extended with $\sigma_\mathrm{is}^2$. 
This goal function was already used, for instance, in \cite{pen2014, kim2020} or \cite{fau2026}.
While $\sigma_\mathrm{is}$ was merely called a nuisance parameter without physical meaning in \cite{pen2014}, it is possible to attribute it to an additional overall scatter in the motion that all unbound galaxies are exposed to.
In this way, the uncertainties are enlarged to investigate if the (diagonal) covariance matrix is missing a component. 
\revision{As also noted in \cite{car2026}, $\sigma_\mathrm{is}$ can partially absorb deviations of the observations from the simple spherical collapse model. Therefore, a comparison of the two-parameter Hubble flow fit with the three-parameter one also yields insights into the limitations of the \cite{bau2020} model.
Moreover, we determine the velocity dispersion calculated from the moment estimate 
\begin{equation}
\sigma_\mathrm{mom}^2 = \frac{1}{n_\mathrm{gal}} \sum \limits_{g=1}^{n_\mathrm{gal}} \left( (v_{\mathrm{c} g} - v^{(\rm{mo}d)}_{\mathrm{c} g})^2 - \Delta v_{\mathrm{c}g}^2 \right) \;,
\label{eq:sigma_mom}
\end{equation}
whose expectation value equals to $\sigma_\mathrm{is}^2$ for the true parameter values to linear order. 
The difference between the two is that $\sigma_\mathrm{mom}$ gives each tracer galaxy the same weight, while $\sigma_\mathrm{is}$ weighs galaxies with large measurement uncertainties down. Therefore, the relation between the two $\sigma$s reveals in which galaxies potential excess scatter is located.
}

\begin{figure*}
\centering
\includegraphics[width=0.42\textwidth]{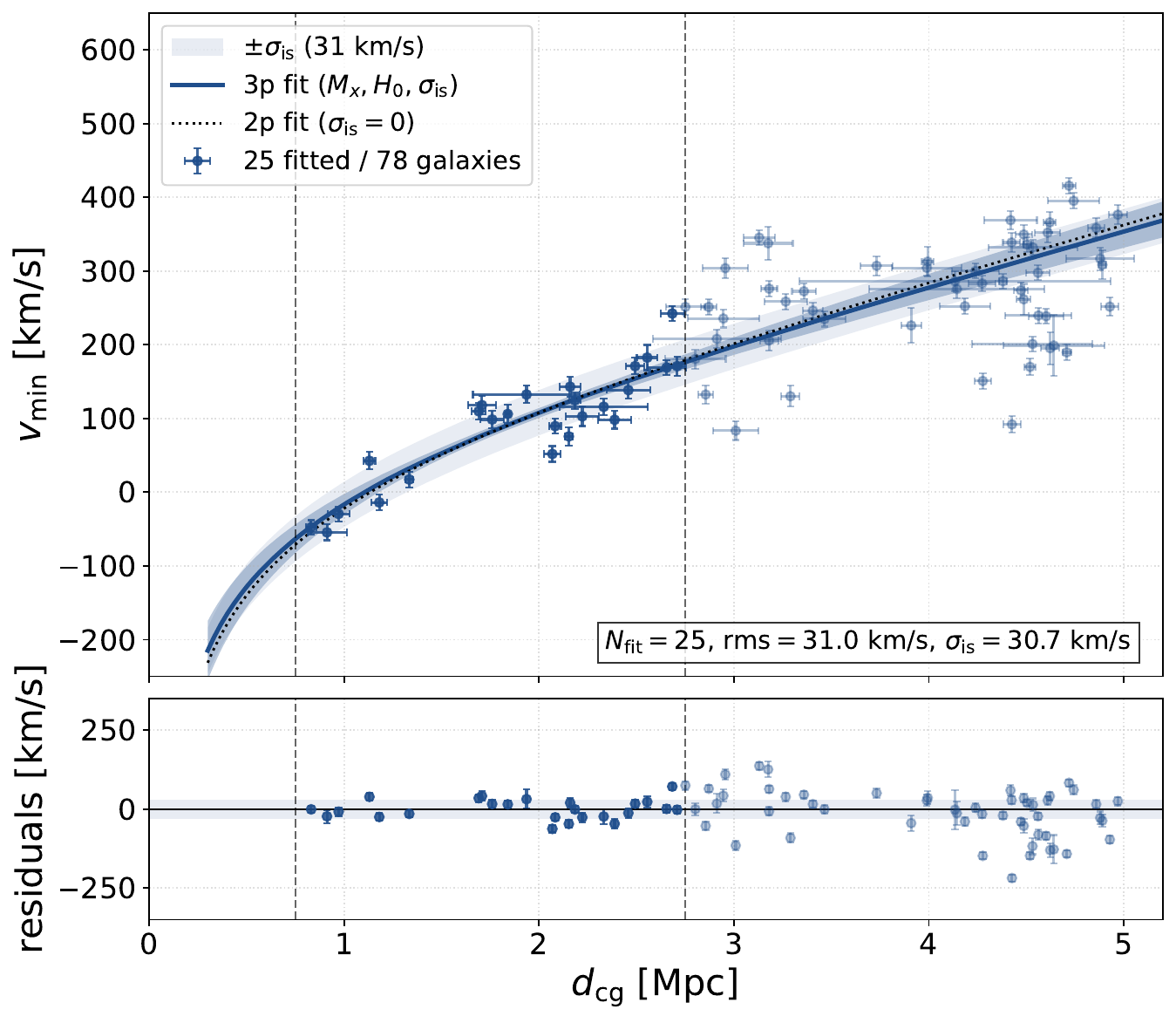} \hspace{3ex}
\includegraphics[width=0.42\textwidth]{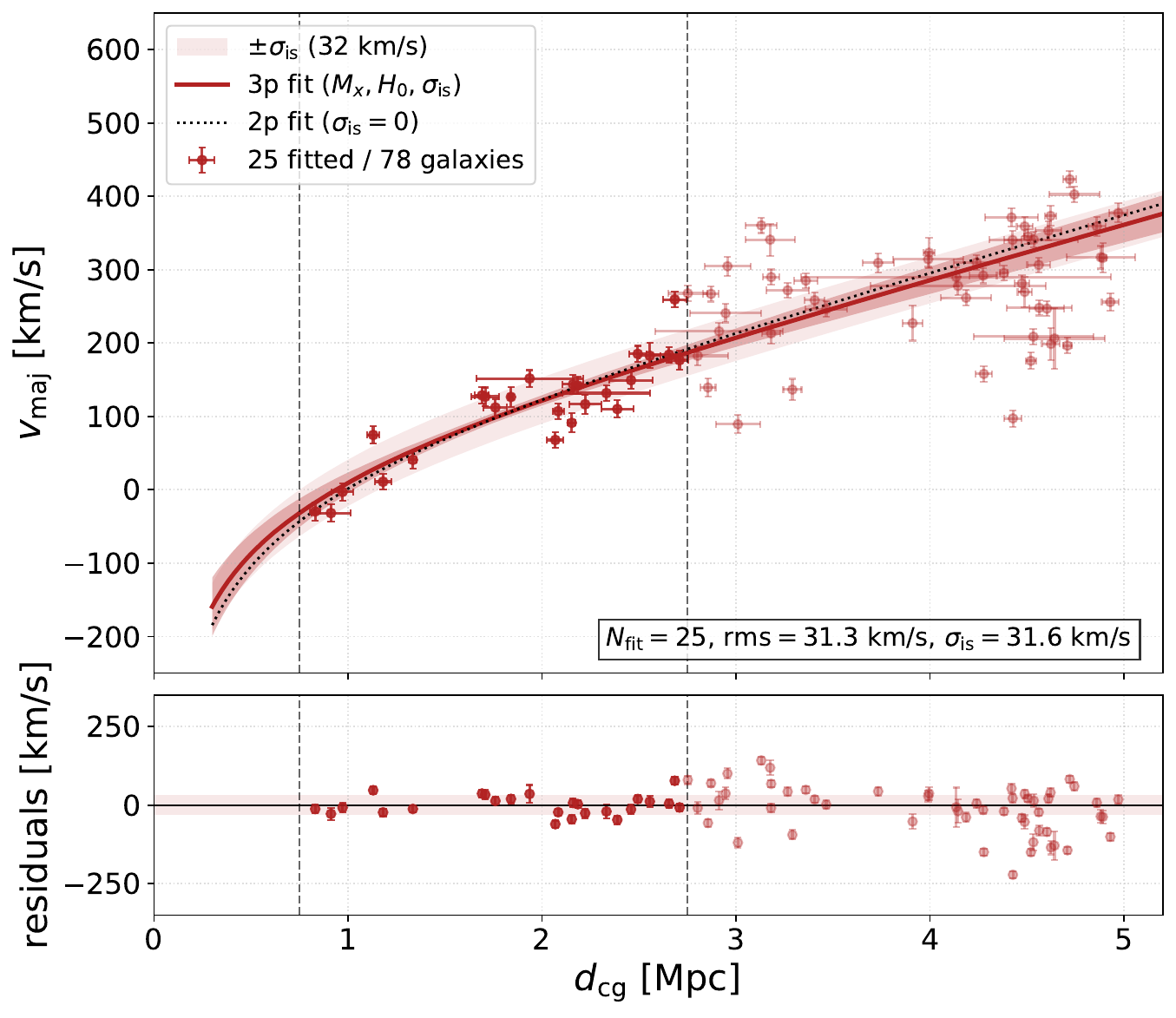}
\caption{Hubble flow of 78~galaxies around the Local Group barycentre within $d_{\mathrm{c}g} \in \left[0.75, 5.00\right]$~Mpc via the minor (left) and major infall model (right). Horizontal and vertical bars denote errors in galaxy distance and velocity measurements (see Section~\ref{sec:infall_models}). Vertical dashed lines mark the distance used for the Hubble flow fit, enclosing 25 galaxies. The Hubble flow fits for $H_0$ and \revision{$M_\mathrm{x}$} and their \revision{68\% credible intervals (first tuple in Table~\ref{tab:fit_results})} are shown as a blue and red \revision{dashed} lines. The fits including $\sigma_\mathrm{is}$ \revision{(last tuple in Table~\ref{tab:fit_results})} are shown as blue and red \revision{solid} lines with \revision{shaded areas} marking the \revision{68\% credible intervals}. Residuals of the data w.r.t.~the \revision{medians} (\revision{with} $\sigma_\mathrm{is}$), $\delta v_\mathrm{inf}$, are shown at the bottom.} 
\label{fig:HFF}
\end{figure*}
To find the optimum parameters, we assume uniform priors: $\revision{M_\mathrm{x}} \in[0.1, 10]\cdot10^{12}\,M_{\odot}$, $H_0 \in [40,120]$~km/s/Mpc and $\sigma_{\mathrm{is}} \in [\revision{0}, 200]$~km/s. 
The results for both infall models and \revision{the three} fitting variants are summarised in Table~\ref{tab:fit_results}.
The corresponding corner plots to show the results and degeneracies for $\revision{M_\mathrm{x}}$,
$H_0$, and $\sigma_{\mathrm{is}}$ can be found in Fig.~\ref{fig:posterior_simple}.
We also show the dependencies for $r_0(H_0,\revision{M_\mathrm{x}})$ as given by finding the zero crossing in the infall velocity. 

\begin{table*}
\caption{\revision{Hubble flow parameters for 25 unbound galaxies having $d_{\mathrm{c}g} \in [0.75, 2.75]$~Mpc as constrained by the corner plots in Fig.~\ref{fig:posterior_simple}. Values are posterior medians with the 68\% credible intervals (16th and 84th percentiles). The fourth column lists the increase in $M_\mathrm{x}$ using the barycentre by \cite{pen2014}. $\sigma_\mathrm{mom}$ is defined in Eq.~\eqref{eq:sigma_mom}. The quality of fit is measured by the posterior predictive $p$-value (PPP) in the last column.}}
\label{tab:fit_results}
\centering
\begin{tabular}{l c c c c c c c c c}
\hline\hline
Model & Infall & $M_x$ & $\Delta M_x^\mathrm{Pen}$ & $M(r_0)$ & $r_0$ & $H_0$ & $\sigma_\mathrm{is}$ & $\sigma_\mathrm{mom}$ & PPP \\
parameters & model & [$10^{12}\,M_\odot$] & [\%] & [$10^{12}\,M_\odot$] & [Mpc] & [km/s/Mpc] & [km/s] & [km/s] & \\
\hline
$M_\mathrm{x}$, $H_0$ & min & $3.16^{+0.39}_{-0.34}$ & $16.3$ & $3.46^{+0.42}_{-0.38}$ & $1.14^{+0.03}_{-0.03}$ & $74.1^{+2.1}_{-2.0}$ & 0.0 & $28.6^{+0.3}_{-0.1}$ & 0.000 \\
$M_\mathrm{x}$, $H_0$ & maj & $2.17^{+0.35}_{-0.31}$ & $13.8$ & $2.37^{+0.38}_{-0.34}$ & $0.99^{+0.04}_{-0.04}$ & $75.9^{+2.1}_{-2.0}$ & 0.0 & $29.0^{+0.4}_{-0.2}$ & 0.000 \\
\hline
$M_\mathrm{x}$, $\sigma_\mathrm{is}$ & min & $2.16^{+0.45}_{-0.44}$ & $26.0$ & $2.36^{+0.50}_{-0.48}$ & $1.06^{+0.07}_{-0.08}$ & 67.66 & $31.1^{+6.1}_{-5.0}$ & $30.1^{+1.4}_{-0.4}$ & 0.553 \\
$M_\mathrm{x}$, $\sigma_\mathrm{is}$ & maj & $1.15^{+0.40}_{-0.37}$ & $10.2$ & $1.25^{+0.43}_{-0.40}$ & $0.86^{+0.09}_{-0.10}$ & 67.66 & $32.0^{+6.2}_{-5.0}$ & $31.2^{+1.6}_{-0.4}$ & 0.533 \\
\hline
$M_\mathrm{x}$, $H_0$, $\sigma_\mathrm{is}$ & min & $2.76^{+0.95}_{-0.82}$ & $18.7$ & $3.02^{+1.04}_{-0.90}$ & $1.11^{+0.08}_{-0.09}$ & $72.2^{+5.2}_{-5.0}$ & $30.7^{+6.2}_{-4.9}$ & $30.5^{+2.2}_{-0.9}$ & 0.546 \\
$M_\mathrm{x}$, $H_0$, $\sigma_\mathrm{is}$ & maj & $1.75^{+0.81}_{-0.67}$ & $9.3$ & $1.91^{+0.88}_{-0.74}$ & $0.94^{+0.09}_{-0.11}$ & $73.3^{+5.1}_{-5.2}$ & $31.6^{+6.3}_{-5.2}$ & $31.0^{+2.4}_{-1.0}$ & 0.569 \\
\hline
\end{tabular}
\end{table*}

\revision{The Hubble flow fits with three free parameters using only our unbound galaxy dataset with $\Theta_1 < 0$ (detailed in Section~\ref{sec:data}) are shown in Fig.~\ref{fig:HFF}.}
As can be read off the parameters and the \revision{credible intervals} from Fig.~\ref{fig:HFF} for both, the minor (left), and the major (right) infall models, adding $\sigma_\mathrm{is}$ mostly increases the \revision{credible intervals} by about a factor of 2 without changing the Hubble flow fitting curve or its parameters significantly.
\revision{The zero posterior predictive $p$-values (PPPs) for the minor- and major-infall-model fits without $\sigma_\mathrm{is}$ indicate that the spherical collapse model is not a good fit to the dataset and that the error bars were certainly under-estimated.
This result is to be expected because, as also found in \cite{car2026}, the velocity distribution of the tracer galaxies has an intrinsic scatter around the Hubble flow that is not accounted for in this model. 
Subsequently obtaining a $\sigma_\mathrm{is}\approx 30$~km/s and no systematic residuals (see also Section~\ref{sec:LG_dipole}) in the three-parameter fit shows that the spherically symmetric collapse model is still adequate for the data, even though 76\% of the tracer galaxies lie in a sheet-like configuration at low supergalactic latitudes of $|\mathrm{SGB}| \le 30^\circ$ and the matter distribution around the sheet is rather model- than data-driven.
The fact that $\sigma_\mathrm{is}$ and $\sigma_\mathrm{mom}$ are approximately equal shows that excess scatter is not concentrated in specific galaxies, implying that the ``coldness" of the Hubble flow is well described by a single $\sigma_\mathrm{is}$ over the entire fitting range.}

\revision{Re-running the same analysis for the barycentre by \cite{pen2014}, we find that all values are well recovered within the 95\% credible intervals, and all but $r_0$ for the minor infall model of the two-parameter fit in the first row of Table~\ref{tab:fit_results} even agree within the 68\% credible intervals. The quality of fit is approximately the same as for our choice of the barycentre. Hence, an agreement of all LG barycentres within their precision also yields agreeing Hubble-flow fit parameters. 
Notably, $H_0$ remains the same to about 1\% and $\sigma_\mathrm{is}$ only shifts to higher values up to 6\% when shifting the barycentre from our choice to the one of \cite{pen2014}. Only the estimated masses are increased by 9\% to 14\% for the major infall models and by 16\% to 26\% for the minor infall models, as indicated in the fourth column of Table~\ref{tab:fit_results}.}

\subsection{Characteristics of the LG Hubble flow fit}
\label{sec:characteristics_LG_HFF}

\begin{figure*}
\centering
\includegraphics[width=0.32\linewidth]{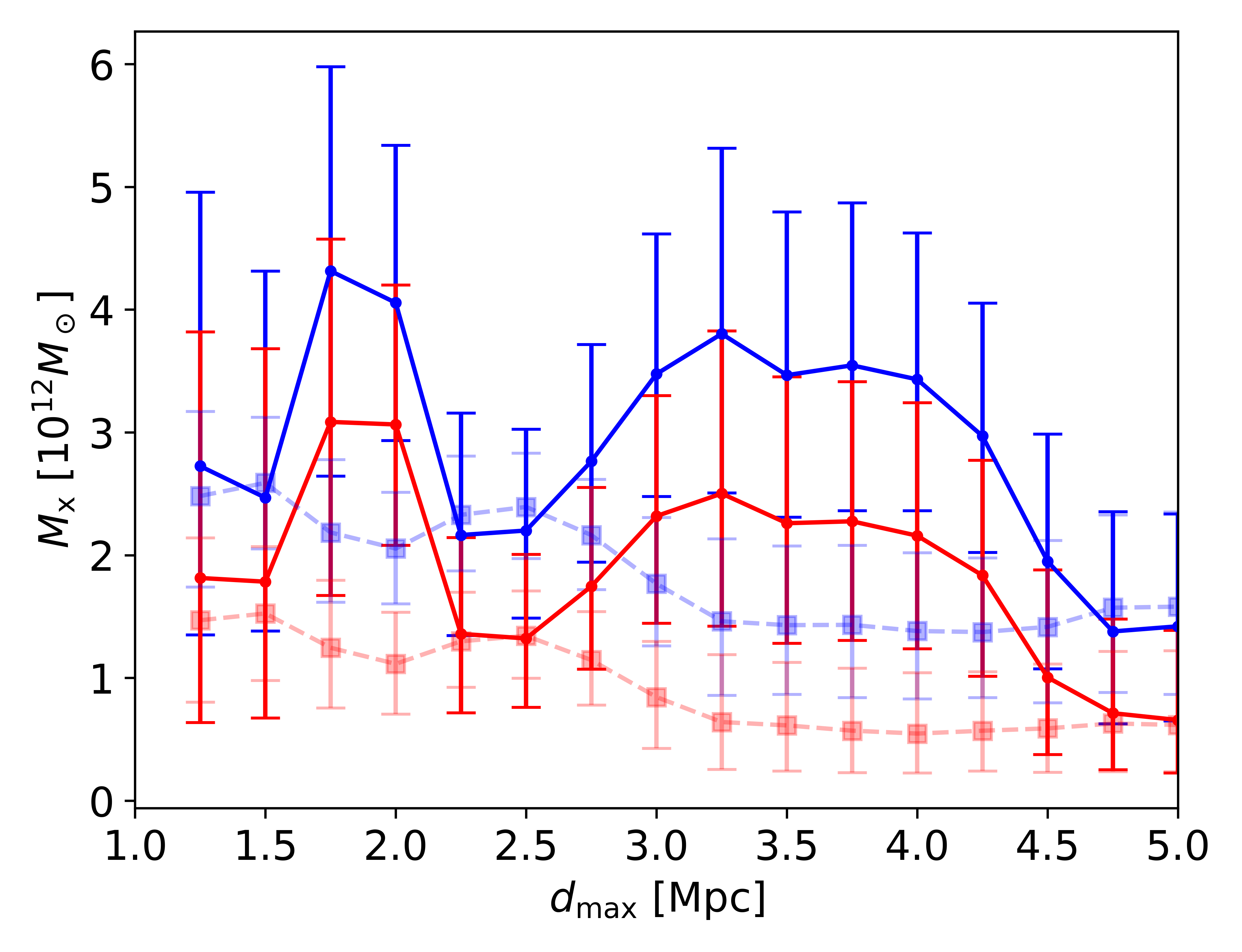}
\includegraphics[width=0.32\linewidth]{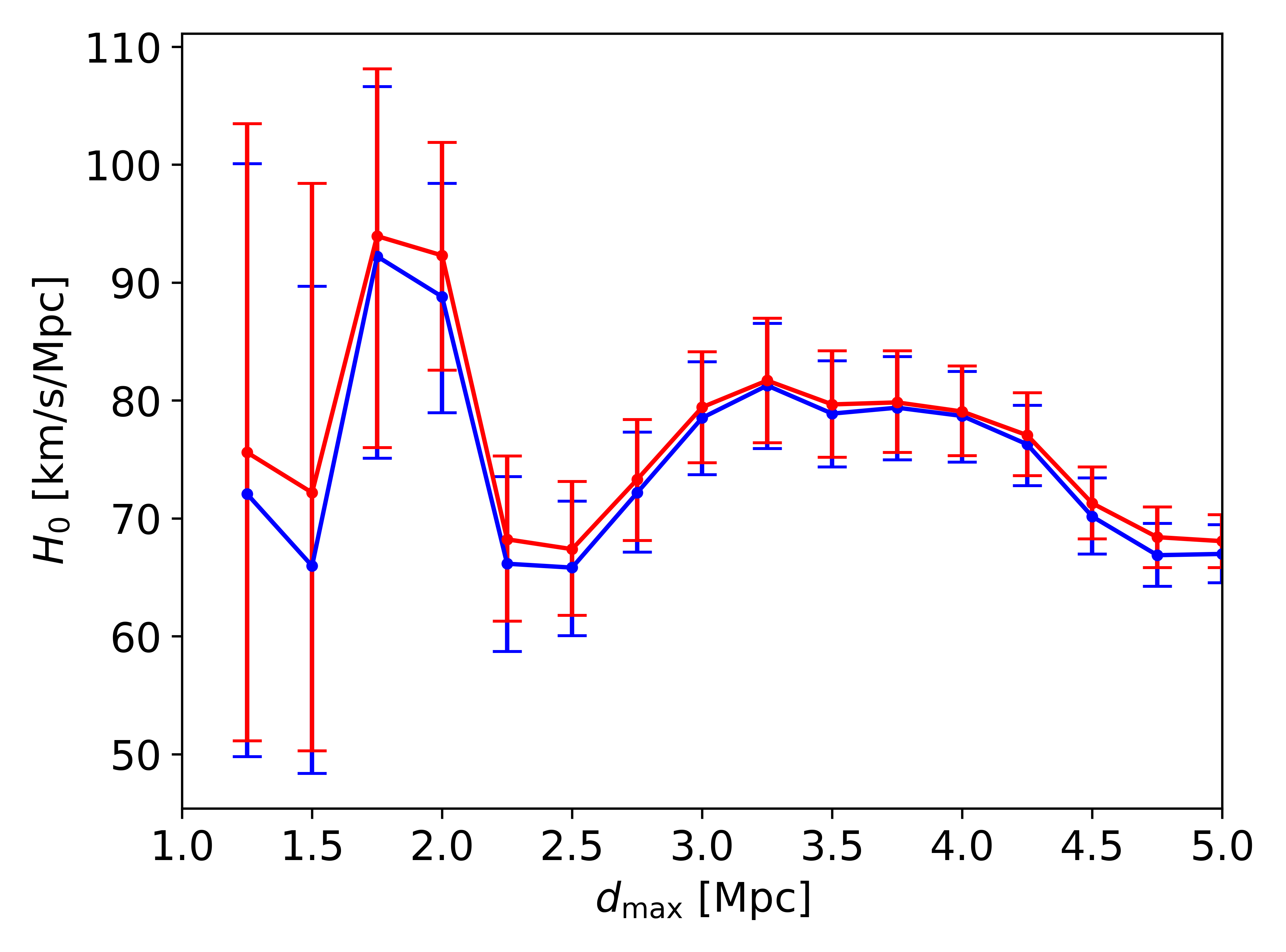}
\includegraphics[width=0.32\linewidth]{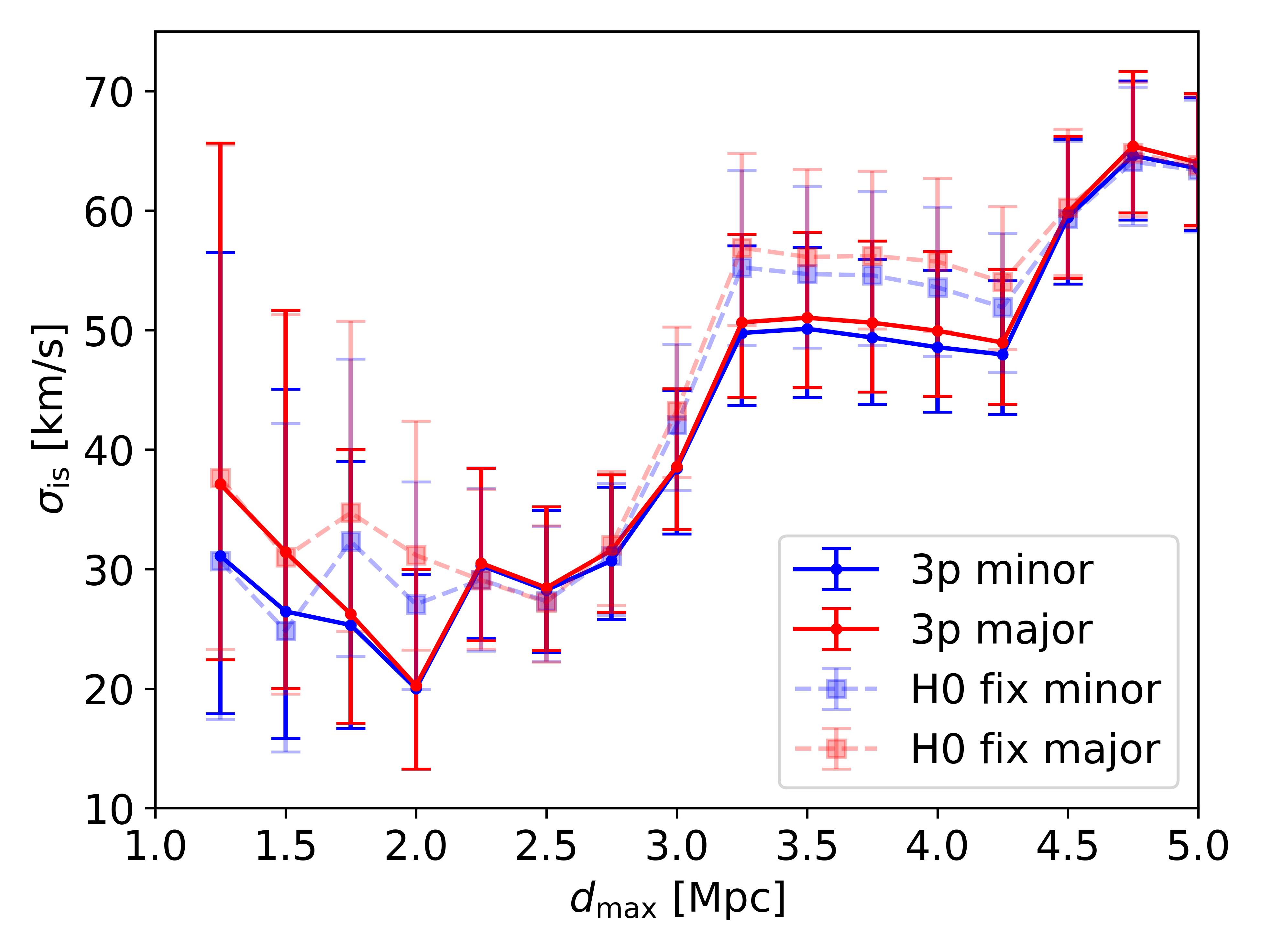}
\caption{\revision{Excess mass, $M_\mathrm{x}$}, (left), the Hubble constant, $H_0$, (centre), and \revision{$\sigma_\mathrm{is}$}, (right) \revision{versus} the maximal distance, $d_\mathrm{max}$, in the Hubble flow fit. The smallest distance is fixed at 0.75~Mpc. All three plots show a clear discontinuity around $d_{\text{max}} = 2.5$~Mpc. It implies the end of the "cold Hubble flow", \revision{as supported by the deviations between the two-parameter fit with fixed $H_0$ and the three-parameter fit shown in the $M_\mathrm{x}$-plot. We thus} expect the most accurate parameters with the most extended LG Hubble flow and the least external perturbations to be extracted around this distance.}
    \label{fig:dmax_dependence}
\end{figure*}

Focussing on the \revision{two-parameter-fit} results \revision{for $M_\mathrm{x}$ and $H_0$}, we first note that $H_0$ is robustly constrained from the minor and the major infall model, leading to coinciding values within their \revision{credible intervals}. 
In contrast, the recovered masses, and the inferred $r_0$, do not agree within \revision{the 68\% credible intervals}. The reason for this can be found in the fact that the velocities of the minor and major infall models vastly agree within their confidence bounds for the galaxies at larger distances, robustly yielding $H_0$, but differences arise at lower distances, explaining the discrepancies in the $M$-values, see also \cite{wag2026} for comparison. 
In the case of M\,81, the major infall model led to a higher mass than the minor infall model, while for the LG, it is vice versa. \revision{This is caused by galaxies in the M\, 81-system with $\lambda \approx 90^\circ$, such that the denominator of Eq.~\eqref{eq:v_maj} diverges on the one hand, but it is also caused by} the amplitudes of the infall velocities at distances close to $r_0$.
\revision{\cite{wag2025} detail in their Eq.~(45),
\begin{equation}
v_\mathrm{r,min} = v_\mathrm{r,maj} + \frac{d_\mathrm{c}\sin^2 \theta_{\mathrm{c}g}}{d^2_{\mathrm{c}g}} \frac{v_\mathrm{c} d_g - v_g d_\mathrm{c}}{\cos\lambda} \;,  
\label{eq:min_maj_comp}
\end{equation}
that the geometry of the structure decides which of the two infall models yields a larger or smaller radial infall approximation and corresponding parameter values in the Hubble flow fit.
If we assume that the LG barycentre is located such that the velocity component perpendicular to our line of sight is very small, $v_{\mathrm{c}\perp} \approx 0$~km/s, as found in \cite{van2012}, the major infall model is almost exactly the radial infall velocity of each galaxy onto the barycentre. 
Then, Eq.~\eqref{eq:min_maj_comp} shows that the major infall model is the better approximation to infer the most accurate Hubble flow fit parameters. 
It also explains why the mass estimates of the minor infall model are subject to larger changes when shifting the LG barycentre.}

\revision{Fixing $H_0$ to the value by \cite{pla2020}, we read from Table~\ref{tab:fit_results} that the median excess mass decreases by 22\% for the minor infall model and by 34\% for the major infall model. The reason for this trend lies in the strong positive correlation between $M_\mathrm{x}$ and $H_0$ in the Hubble flow fit. Hence, if the inferred $H_0$ is biased, $M_\mathrm{x}$ is biased in the same direction. In contrast, $\sigma_\mathrm{is}$ remains approximately constant in this comparison, which means that this parameter is less correlated to $H_0$ and $M_\mathrm{x}$ and actually absorbs the velocity scatter as intended.}

Comparing the \revision{masses obtained from the three-parameter fit} with existing literature based on \revision{similar} Hubble flow fitting approaches, the major infall model yields $M$ and $r_0$ in good agreement with \cite{kar2009} and \cite{pen2014}. 
\cite{kas2018} obtained even lower masses and $r_0$. 

In comparison to \cite{mak2025a} that selected only 7 galaxies in the Hubble flow, we note that there is further structure in the Hubble flow when we do not select a few galaxies that fall directly on the Hubble flow fitting curve of Eq.~\eqref{eq:hubble_flow} but fit all 25 isolated galaxies within $\left[0.75, 2.75 \right]$~Mpc distance from the LG barycentre. 
To investigate the robustness and scatter around the Hubble flow fit with increasing distance from the LG barycentre, Fig.~\ref{fig:dmax_dependence} plots \revision{the excess mass $M_\mathrm{x}$} (left plot) and $H_0$ (centre plot) for different maximal distances $d_\mathrm{max}$, respectively. 
The minimum distance for the Hubble flow fit is fixed at 0.75~Mpc \revision{with the first galaxy being located at 0.83~Mpc}. 
Fig.~\ref{fig:dmax_dependence} (right) additionally shows the velocity dispersion around the Hubble flow fit \revision{represented by $\sigma_\mathrm{is}$} and thus analyses how cold the Hubble flow is at different distances. 

\revision{The figure compares the three-parameter fit and the two-parameter fit with fixed $H_0$ from Table~\ref{tab:fit_results}.
For the three-parameter fit, the} curves for the mass and $H_0$ follow a same trend \revision{in which $M_\mathrm{x}$, but also $M$ just differ by a constant,} and $H_0$ are both steeply decreasing, reaching a plateau of a local minimum around 2.5~Mpc and are then increasing again. 
As already noted in \cite{wag2026}, $M$ and $H_0$ are positively correlated in the Hubble flow fit, so that the correlation between the two curves is explained. 
Interpreting the plateau around $d_\mathrm{max} \approx 2.5$~Mpc as the radius that includes all constituents of the LG, the rising $M$ at larger distances hints at additional massive structures \revision{outside the LG}. 
The discontinuity in the Hubble flow fit can thus be understood as the end of the LG's cold Hubble flow and the transition into the Council of Giants' influence. 
\revision{This interpretation is supported by the two-parameter fit with $H_0$ fixed. As shown in Fig.~\ref{fig:dmax_dependence} (left), $M_\mathrm{x}$ is slightly decreasing instead of increasing beyond $d_\mathrm{max}=2.5$~Mpc. The excess velocities of galaxies beyond 2.5~Mpc towards the Council of Giants can only be accommodated by a lower $M_\mathrm{x}$ together with an increase in $\sigma_\mathrm{is}$ because the mass has a lower bound from the constraints by galaxies close to $r_0$. The opposite trends of $M_\mathrm{x}$ in the three-parameter fit (rising with $H_0$) and in the fixed-$H_0$ fit (falling) beyond 2.5 Mpc are thus two signatures of the same external perturbation by the Council of Giants.}

\revision{Determining the radial distance of the discontinuity, the $H_0$-plot of Fig.~\ref{fig:dmax_dependence} suggests a low value of $d_\mathrm{max} \approx 2.5$~Mpc. Yet, combined with the larger error bars of the $M_\mathrm{x}$-plot and the shallower transition of $\sigma_\mathrm{v}$, the best estimate from all three plots together reads $d_\mathrm{max} = (2.625 \pm 0.125)$~Mpc. The value and its uncertainty are thus obtained from a transition between the bins at 2.5~Mpc and 2.75~Mpc. Without attributing the discontinuity to an observed structure, the same behaviour of the Hubble flow is found in \cite{wem2026}. Within their constrained-simulated LG's planar structure, the peculiar velocities form an outflow away from the LG around 2.56~Mpc. This distance is the same as the distance of NGC\; 404 to the LG barycentre, which is the last galaxy on the Hubble flow whose major disturber is MW or M\,31, see Table~\ref{tab:bigtable}.}   

A similar size for the maximum extent of the LG was found in \cite{mcc2014}, 2.44-2.94~Mpc, using a different approach: 
The LG's and Council of Giants' masses were determined from the $K$-band luminosity of their major galaxies and assuming that mass traces light. 
The mass ratio between the Council of Giants and the LG then constrains the ratio of the radii of both galaxy groups. 
The radial extent for the LG was robustly constrained for various assumptions, for instance, from distributing the mass in a cylindrical geometry or in a spherical geometry and assuming equal densities at the LG's extent.
The spherical geometry yielded the largest radial extent in \cite{mcc2014}.
Since our value is lower than 2.94~Mpc, we confirm the rather axi-symmetric than spherical arrangement of the galaxies in 2.0-3.0~Mpc from the Local Group from a complementary, dynamical viewpoint.
Moreover, we also find support for a cylindrical shape of the LG based on the analysis done in Section~\ref{sec:embedding}. 

Comparing the radial velocity dispersion around the Hubble flow fit (Fig.~\ref{fig:dmax_dependence}, right) with results previously obtained, we find that our results are in agreement with \cite{kar2009} ($\sigma_\mathrm{v} \approx (25\pm 10)$~km/s for $d_\mathrm{max}=3$~Mpc) and \cite{kas2018} ($\sigma_\mathrm{v} \approx 23$~km/s for $d_\mathrm{max}=2.5$~Mpc). 
\revision{Since most of the galaxies we analysed are also lying within a planar structure, we can independently corroborate the constrained-simulation-based velocity dispersions found in \cite{wem2026} of similar amplitudes with the same trends.}

In contrast, \cite{pen2014} obtain a higher $\sigma_\mathrm{v} \approx (50\pm 4)$~km/s for $d_\mathrm{max}=3$~Mpc, which is in tension with our results. 
The difference arises partly from the fact that \cite{pen2014} used data that were updated in the mean time. 
Besides that, they performed a joint fit for many parameters and obtained a LG barycentre position with $M_\mathrm{MW}/M_\mathrm{M31}=0.54$. 
As shown in \cite{kar2006} and \cite{kas2018} \revision{and in Section~\ref{sec:Bayesian_fit}}, the radial velocity dispersion around the Hubble flow fit increases for lower mass ratios than the one chosen here. 
Moreover, the different \revision{joint} fitting function contributes the major part to the increased $\sigma_\mathrm{v}$ in \cite{pen2014}. 
On the whole, combining the findings from Section~\ref{sec:embedding} with the evolution of \revision{$\sigma_\mathrm{is}$} as shown in Fig.~\ref{fig:dmax_dependence} (right), our results agree well with the explanation of the cold Hubble flow being caused by the sheet-like local embedding and the proximity of the Local Void put forward in \cite{ara2011}.
The very small velocity dispersion of about 15~km/s in \cite{mak2025a} is \revision{rather} explained by the selection of only 7 galaxies out to 1.4~Mpc from the LG's barycentre than from any ``super-cold" Hubble flow, as detailed in \cite{ara2011}. 
\revision{This statement is supported by re-running the two-parameter Hubble flow fit with fixed $H_0$ using the major infall model for the 16 galaxies whose major disturber is either MW or M\,31 out to $d_\mathrm{max}=2.56$~Mpc. The resulting $\sigma_\mathrm{is}$ yields 26~km/s, which is between the 32~km/s from Table~\ref{tab:fit_results} and the 15~km/s of \cite{mak2025a}, see also Table~\ref{tab:discussion} for further details.}

\subsection{Potential selection effects: Peculiar velocities and their correlation to other galaxy properties}
\label{sec:baryonic_physics}

To identify potential biases or selection effects, for the 42 galaxies with TRGB-based distances $d_{\mathrm{c}g}<3.5$~Mpc listed in Table~\ref{tab:bigtable}, we check if their peculiar infall velocities show any correlation with properties like their boundedness, $\Theta_1$, their specific star formation rate, $P$, their relative gas mass, $\text{log} (M_\mathrm{gas}/M_\star)$, or their position in the supergalactic coordinate system. 

\revision{A summary of correlations for different properties and the peculiar velocities is shown in Fig.~\ref{fig:spearman}. As the figure shows, no significant correlation can be found. In more details,} Fig.~\ref{fig:v_pec_correlation} shows the peculiar velocities on top of the \revision{three-parameter} Hubble flow fit from Table~\ref{tab:fit_results} depending on these quantities. 
As is obvious from visual inspection, no particular linear or non-linear trend arises. 
To quantify the correlations between the peculiar velocities and other characteristics, we calculate the Pearson correlation coefficient, $r$.
As can be read off the plot legends, \revision{$\left|r \right| \le 0.31$} for all correlation coefficients, indicating that the correlations are weak to negligible.

From Fig.~\ref{fig:v_pec_correlation} (top, left), we conclude that the dispersion of peculiar velocities of isolated galaxies is independent of their degree of isolation from their major disturber. 
One could have expected that some members of the Hubble flow with negative $\Theta_1 \approx 0$ may be peripheral members of nearby groups and would have large peculiar velocities. 
Yet, this is not the case here.

\citet{mak2025a} considered a sample of 11 nearby dwarf galaxies with distances $d_{\mathrm{c}g}<1.4$~Mpc but located beyond the 0.45~Mpc radius around the MW and M\,31. 
The authors obtained a very low peculiar velocity dispersion of 15~km~s$^{-1}$, having excluded 4 galaxies (Tucana, Cetus, Pegasus, NGC\,6822) as not participating in the initial infall process. 
The argument for exclusion was the absence of active star formation in these galaxies at the present epoch due to gas stripping during their close interaction with MW or M\,31. Possible scenarios of such events, which disrupt the assumed radial nature of galaxy motions, were discussed by \citet{tey2012}.

To assess the role of this factor, Table~\ref{tab:bigtable} provides the relative gas content in the galaxies of our sample, $M_\mathrm{gas}/M_\star$, as well as the dimensionless parameter $P= \log(r_\mathrm{SFR}T/M_\star)$. 
It characterises the current star formation activity in the galaxy: in the case $P=0$, the galaxy would manage to reproduce its observed stellar mass, $M_\star$, over the cosmological time $T$ at the currently observed star formation rate $r_\mathrm{SFR}$. 
To determine $r_\mathrm{SFR}$, the galaxy's flux in the far ultraviolet ($FUV$) or the flux in the H$\alpha$ line (in the absence of $FUV$ data) was used. 
Details are given in the UNGC catalog, \citet{kar2013}. 
We assume that a dwarf galaxy has experienced gas stripping from its shallow potential well due to ram pressure stripping during interaction with a host galaxy if $M_\mathrm{gas}/M_\star<1/5$ or $P<-1.0$ holds for it.

Fig.~\ref{fig:v_pec_correlation} (top, centre) shows the peculiar velocities versus $P$.
Only 7 galaxies, NGC\, 404, [KK2000]03, KDG\, 162, Hedgehog, KKR\, 25,
KK\, 258 and Tucana, are in a state of depressed star formation with $P<-1.0$. 
No excess in peculiar velocities is observed for them compared to galaxies with $0 \le P \le 1$. 
Another five dSph-type dwarfs, Sculptor~A, Sculptor~B, DoI, Hydrus~A and Tucana~B, also exhibit inhibited star formation. 
Their radial velocities remain unmeasured. 
Based on the data in this plot, it can be assumed that about 80\% of the isolated dwarfs around the LG are participants in the initial infall towards the MW and M\,31 and $P$ is no selection criterion to identify Hubble flow galaxies.

Next, Fig.~\ref{fig:v_pec_correlation} (top, right) shows the peculiar velocities versus $\text{log} (M_\mathrm{gas}/M_\star)$.
As expected, most of the isolated dwarfs have a rich gas content with a median ratio $M_\mathrm{gas}/M_*\simeq 1$, meaning most of them have not yet experienced a close encounter with a host galaxy. 
The gas-poor dwarfs with $M_\mathrm{gas}/M_*<1/5$ do not stand out among the others by an excess in their peculiar velocity, except for the transient-type dwarf galaxy ESO\,006-001. 
Its main population is old; however, there are young stars with an age of less than 100~Myr in the galaxy's centre \citep{mak2023}. Neutral gas is not detected in ESO\,006-001, but an HI cloud with a radial velocity difference of only 14~km/s has been found nearby at a projected separation of 9~kpc. Hence, there is no obvious selection effect for infall velocities based on their characteristics. 


In addition, we investigate potential biases due to the locations of the galaxies. 
The bottom row of Fig.~\ref{fig:v_pec_correlation} shows the dependence of the peculiar velocities on the supergalactic latitude (bottom, left), the supergalactic longitude (bottom, centre), and the distance from the LG barycentre (bottom, right). 
\revision{The trend for increasing peculiar velocities for galaxies at increasing $d_{\mathrm{c}g}$ is not significant, but is consistent with our findings in Section~\ref{sec:characteristics_LG_HFF} that the Council of Giants is pulling these galaxies outward.}
With the exception of two cases (ESO\,006-001 and NGC\,6789 with infall velocities \revision{around} -100~km/s), the largest dispersion of peculiar velocities is characteristic of galaxies in the plane of the Local Sheet, which may be due to the influence of neighbouring groups.
\revision{NGC\,6789 is the only candidate galaxy in our sample to test the prediction of \cite{wem2026} that their sheet-like LG geometry causes peculiar velocities of more than 100~km/s for galaxies with $|\mathrm{SGB}| \ge 40^\circ$. 
However, its peculiar velocity is -95~km/s and thus slightly below the threshold and it is excluded in the dataset of \cite{wem2026}.}

\subsection{LG Motion in its environment}
\label{sec:LG_dipole}

To investigate potential excess velocities of the LG with respect to the surrounding structures, \revision{we investigate whether the residuals of the Hubble flow fits are random scatter or still contain a left-over bulk flow velocity.} 
We \revision{employ} the method already pursued in \citet{tul2008}. 
Fixing the Hubble flow fit parameters $H_0$ \revision{$M_\mathrm{x}$, and $\sigma_\mathrm{is}$} as stated in Table~\ref{tab:fit_results}, we determine the excess velocity of all galaxies within $d_{\mathrm{c}g} < 5$~Mpc around the LG's barycentre \revision{from the residuals $\delta v_{\mathrm{inf} g}$ for each galaxy $g$ around the Hubble flow (Fig.~\ref{fig:HFF}, bottom). As only $\hat{\boldsymbol{r}}_g\cdot\boldsymbol{v}_\mathrm{LG}$ is observed along our line of sight and the tracers lie anisotropically in the Local Sheet, we use the weighted least-squares dipole estimator
\begin{equation}
\boldsymbol{v}_\mathrm{LG} = -\mathsf{A}^{-1}\sum_g \frac{\hat{\boldsymbol{r}}_g \delta v_{\mathrm{inf}g}}{\sigma_g^2}  \quad \text{with} \quad  \sigma_g^2=\Delta v_{\mathrm{c}g}^2+\sigma_\mathrm{is}^2 \;,
\end{equation}
and $\mathsf{A} = \sum_g \hat{\boldsymbol{r}}_g \hat{\boldsymbol{r}}_g^\top/\sigma_g^2$. 
The eigenvalues of $\mathsf{A}/\mathrm{tr}\,\mathsf{A}$ are 0.60, 0.32 and 0.08, the smallest along the Local Sheet normal, where $\boldsymbol{v}_\mathrm{LG}$ is about three times less constrained.} 
\revision{The residuals can be obtained from a pure Hubble law, $H_0 d_g$, for all galaxies along our line of sight, fixing $H_0$ or fitting $H_0$, or incorporating the impact of the collapsing LG mass in addition.} 

\revision{Table~\ref{tab:LG_bulkflow} summarises the resulting $\boldsymbol{v}_\mathrm{LG}$ for all options. 
As indicated by the $p$-values in the last column of the table, the residuals do not have a significant bulk flow velocity. Moreover, when estimating bulk flows in the vicinity of collapsing structures, the impact of the structures' mass needs to be taken into account, otherwise bulk flow velocities may be biased high. 
Re-running the analysis for the LG barycentre of \cite{pen2014}, the same statements are obtained, even though the $p$-values are lower and residuals are slightly increased.}
The low $|v_\mathrm{LG}|$ thus suggests that the LG barycentre is not undergoing any anomalously strong coherent flow relative to its immediate environment and the direction may thus be random.
\revision{The analyses also show that bulk flow velocities may arise when the location of the barycentre is not properly assigned.}

\citet{tul2008} obtained $|v_\mathrm{LG}|=(66\pm24)$~km/s towards $\mathrm{SGL}=(150\pm37)^{\circ}$, $\mathrm{SGB}=(+53\pm20)^{\circ}$ relative to a sample of 158 galaxies with measured distances between 1.1~Mpc and 7.0~Mpc. 
They also concluded that this amplitude is \revision{not significantly} above zero. 
So overall, after the Hubble flow fit, no significant bias in form of a bulk flow remains. To visualise that the LG bulk motion is random, Fig.~\ref{fig:vectorplot_dipole} shows the peculiar motions of the isolated galaxies with their amplitude and direction.
The large positive peculiar velocities of DDO\,147 and ESO\,274-001 can be attributed to their motion towards the massive neighbouring groups M\,94 and Cen\,A, respectively.

\section{Discussion}
\label{sec:discussion}

The Local Volume of galaxies within 5~Mpc around the Milky Way contains almost 500 galaxies and is about 90\% complete down to $\log(L_K/L_\odot)=7.0$ and 75\% complete down to $\log(L_K/L_\odot)=6.0$. 
In this work, we assembled the latest compilation of 78 galaxies in this volume that are not bound to a major host in the Council of Giants to the most up-to-date, homogeneous dataset of unbound galaxies with TRGB-distances and radial velocity measurements as listed in Tables~\ref{tab:bigtable} and \ref{tab:bigtable2}. 

Characterising the dataset in terms of its spatial orientation within the Local Sheet, we extend the work by \cite{lib2015} and consider the orientation of the LG as a whole in the Council of Giants and its embedding between the Local Void and the Virgo Cluster. 
We conclude from Fig.~\ref{fig:geometry_evaluation}, that the LG appears cylindrical \revision{up to} its turnaround radius with principal axis ratios around $b/a \approx c/a \approx 0.2$. 
Increasing the volume to twice the turnaround radius, it becomes planar with $b/a \approx 0.8$, $c/a < 0.5$. 
The orientation of this volume is approximately aligned with the orientation of the Council of Giants ($\alpha_n \le 27^\circ$) and orthogonal to the direction of the Virgo cluster. 
Increasing the volume to a radius of 3~Mpc around the LG's barycentre, the orientation with respect to the Council of Giants and the Local Void both stabilise to an alignment with angles of $3^\circ < \alpha_n < 24^\circ$. 
Towards Virgo, the orientation angle remains almost orthogonal with $\alpha_n \approx 95^\circ$.
\revision{Our findings are consistent with those of \cite{mcc2014}, \cite{neu2020}, and \cite{wem2026} and add further details.}

Performing a Hubble flow fit to estimate $H_0$ and $M$, we used the model of \cite{bau2020}. 
In contrast to other fitting functions, e.g.~\cite{pei2006} or \cite{pen2014}, the \cite{bau2020} model is \revision{a closed-form analytic solution for the Hubble flow around} an isolated spherical overdensity in an isotropic and homogeneous background mass density.
As distance range, we use $d_\mathrm{min}=0.75$~Mpc and $d_\mathrm{max}=2.75$~Mpc. 
The end of Hubble flow was chosen consistently to the change in the spatial configuration, aligning to the Council of Giants, and to the rising \revision{velocity dispersion} around the fit beyond the plateau at $d=2.5$~Mpc.
\revision{It coincides with the last Hubble flow galaxy having M\,31 as its major disturber and is in accordance with similar findings by \cite{wem2026}.}

\revision{Similarly to \cite{car2026}, we systematically compared three Hubble flow fits with each other to investigate the impact of a scatter in the radial infall velocity, $\sigma_\mathrm{is}$, and the impact of fixing $H_0$ on the inferred enclosed mass. 
The results in Table~\ref{tab:fit_results} show that error bars are under-estimated in the fit without $\sigma_\mathrm{is}$. 
It shows that there is a strong correlation between $H_0$ and the enclosed mass as well.
Re-running the analysis for the LG barycentre by \cite{pen2014}, we find that the major infall model is a more robust and accurate approximation to the radial infall velocities than the minor infall model, if M\,31 is radially falling onto the MW as found in \cite{van2012}. 
The inferred masses increased for the shifted barycentre, while $H_0$ remained the same to percent-level. 
Irrespective of the barycentre, no significant bulk-flow velocity was found.}

\revision{Methodologically, Tables~\ref{tab:fit_results} and \ref{tab:discussion} show that the most decisive sources of systematic uncertainties and biases are the selection of Hubble flow galaxies, the range of distances considered for the Hubble flow, and the fitting function itself.  
The coldness of the Hubble flow is clearly depending on the selection of galaxies, which is supported by the inferred $\sigma_\mathrm{v} \approx \sigma_\mathrm{is}$ when only using LG-attributed galaxies or even selecting 7 galaxies whose history seems to follow the Hubble flow as in \cite{mak2025a}.
Replacing the fitting function of \cite{bau2020} by the one of \cite{pen2014}, the values for $H_0$ and $M(r_0)$ decrease, while $\sigma_\mathrm{v}$ remains similar, as~\citet{car2026} show from simulations. }

\revision{We also note that, \cite{pen2014} is the fit with the highest $\sigma_\mathrm{v}$ in Table~\ref{tab:discussion}. 
This is caused by some galaxies with preliminary
distance or line-of-sight-velocity measurements and also by the
joint fit of $H_0$, $M$, $\sigma_\mathrm{v}$ and the location of the LG barycentre. We show that improved data quality and first fixing the barycentre and then
pursuing a Hubble flow fit increases the fit quality. 
However, the mass constraint cannot be tightened, as its value mainly relies on a few galaxies around $r_0$. 
}

\begin{figure}
\centering
\includegraphics[width=0.48\textwidth]{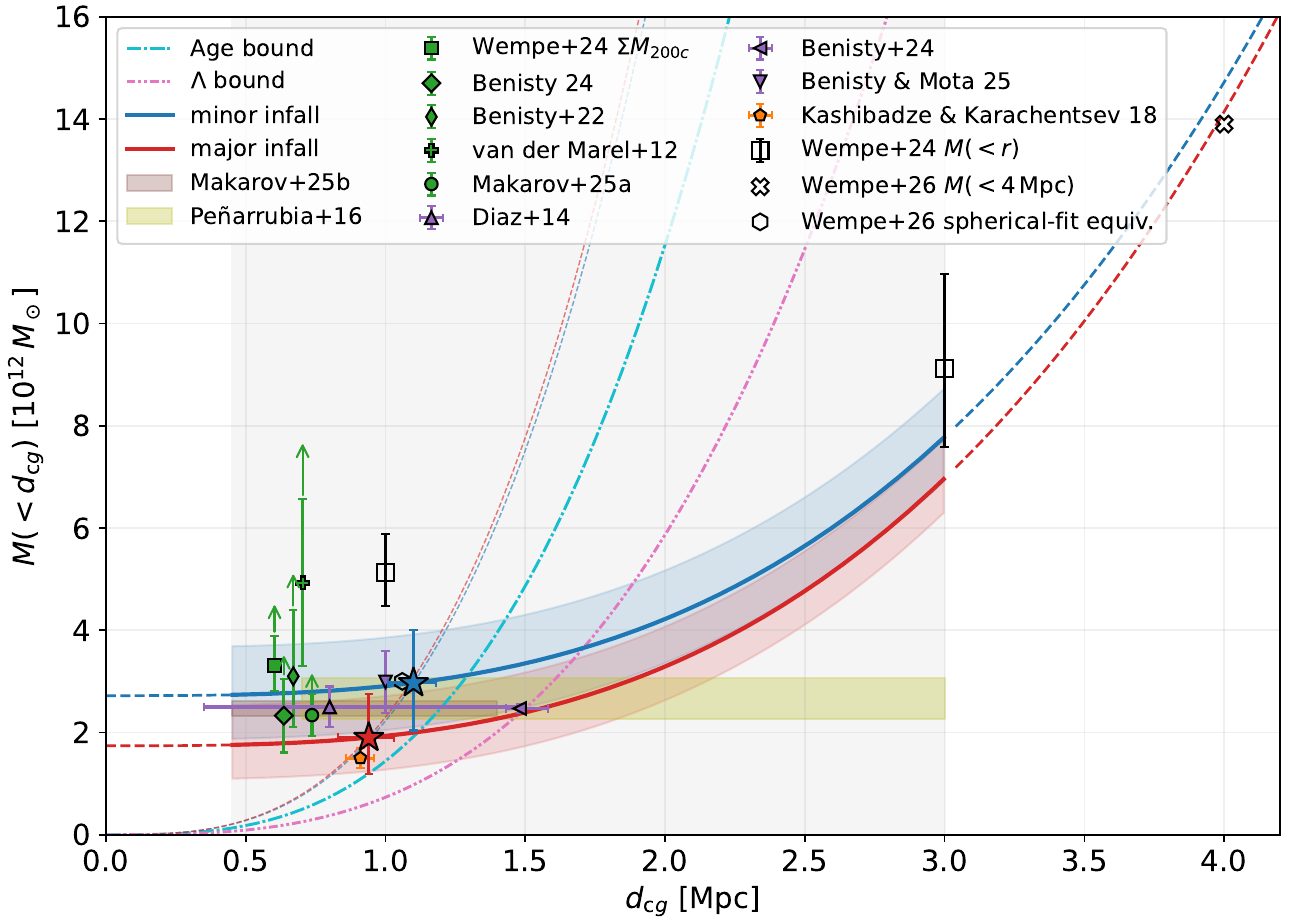}
\caption{\revision{Enclosed masses versus radius from this work (minor and major infall stars and curves with 68\% credible intervals, with extrapolation as dashed lines to regions not covered by LG data) and complementary studies. Age bound from \cite{san1986}, $\Lambda$-bound from \cite{pav2014}.}}
\label{fig:discussion}
\end{figure}

\revision{As most tracer galaxies are located in a planar structure, the isotropic infall onto the enclosed LG point mass is a simplified model.
Yet, it is still compatible with the data, as the quality of fit shows.
Fig.~\ref{fig:dmax_dependence} reveals that the gravitational attraction of the Council of Giants increases the local $H_0$-value for $d_\mathrm{max} > 2.75$~Mpc, so that it is obvious that the Hubble flow fit is not directly inferring the cosmological background $H_0$. To extract the cosmological $H_0$, the impact of these local gravitational potentials needs to be modelled and removed, see \cite{car2026}.} 

\revision{Comparing the $M(r)$ reconstruction of our best estimates  $M(r_0)=1.91^{+0.88}_{-0.74} \times 10^{12} M_\odot$ (major infall) and $M(r_0)=3.02^{+1.04}_{-0.82} \times 10^{12} M_\odot$ (minor infall), averaged to $M(r_0)=(2.46\pm 0.63) \times 10^{12} M_\odot$, with others works in Fig.~\ref{fig:discussion}, there is an overall agreement of all listed results, including the spherical collapse fit by \cite{wem2026}. 
Complementary methods, for instance, the projected-mass estimator of \cite{mak2025b} or the virial mass of \cite{dia2014} also yield consistent masses. 
Despite the oversimplified modelling, the inferred collapsed LG masses are also in agreement with the minimum-mass bound set by \cite{pav2014} and also by the bound linking the zero-velocity radius with the age of the universe \citep{san1986}.
Only the timing-argument mass by \cite{van2012} and the sheet-like constraint simulation by \cite{wem2026} diverge for $d_{\mathrm{c}g} < 3$~Mpc. 
The former estimate is brought into agreement with our estimates after accounting for the cosmic scatter and including additional dynamical evaluations, similarly to the mass reduction due to the Large Magellanic Cloud and cosmic scatter found in \cite{ben2022}. \cite{wem2026}, instead, keep the dark-matter dominated timing-argument mass within $d_{\mathrm{c}g}$, compensate for it by an under-dense transition and finally agree with our reconstruction for $d_{\mathrm{c}g} > 3$~Mpc.
They thus obtain a 2-3 times larger $M(r_0)$ than our reconstruction,which is hard to explain by a sheet-like geometry alone. For in-plane tracers outside it, a flattened mass exerts a stronger pull than a sphere of equal mass. An external outward pull could in principle mask a central mass excess, but the tidal pull of the Council of Giants is negligible close to $r_0$ and becomes relevant only beyond 2.5~Mpc. It could be explained by the LG's evolution history if most of the excess mass was assembled only recently, so that the tracers’ time-integrated deceleration reflects a smaller mass.}

\revision{In contrast, our reconstruction does not require additional dark matter outside the MW and M\,31 halos and just follows the mean cosmic background density at larger radii.
Elaborate tests of residuals revealed no systematic deviations hinting at missing ingredients.}

It is evident that future deeper sky surveys in the optical range and in the neutral hydrogen HI line will add new participants to the local Hubble flow diagram to \revision{distinguish the two models from each other and further constrain its contents.}


\begin{acknowledgements}
We cordially thank Marcel Pawlowski, Thomas Buchert, Louis Strigari \revision{and the anonymous referee} for helpful comments. \revision{JW gratefully acknowledges funding by an O'Shaughnessy Ventures Fellowship.} IK and AP are supported by the Russian Science Foundation grant No 24-12-00277, ``Cosmography of the Local Volume of the Universe within 15 megaparsecs". DB is supported by the COST Action CA24101.
\end{acknowledgements}


\bibliographystyle{mnras}
\bibliography{ref}

\newpage
\onecolumn
\appendix
\section{Datasets used}
\label{app:data_sets}

\small
\setlength{\LTcapwidth}{\textwidth}
\begin{longtable}{@{}lrrrrrrrrcc@{}}
\caption{Properties of nearby unbound Local Volume galaxies out to $d_\mathrm{cg}=3.5$~Mpc.\label{tab:bigtable}} \\
\toprule
Name & RA & Dec & $d_{\mathrm{g}}$ & $v_\mathrm{h}$ & $\Theta_1$ & MD & $P$ & $\log\frac{M_{\mathrm{gas}}}{M_*}$ & Ref. $d_{\mathrm{g}}$ & Ref. $v_\mathrm{h}$ \\
 & [deg] & [deg] & [Mpc] & $[\mathrm{km}/\mathrm{s}]$ & & & & & & \\
\midrule
\endfirsthead
\caption[]{(continued)}\\
\toprule
Name & RA & Dec & $d_{\mathrm{g}}$ & $v_\mathrm{h}$ & $\Theta_1$ & MD & $P$ & $\log\frac{M_{\mathrm{gas}}}{M_*}$ & Ref. $d_{\mathrm{g}}$ & Ref. $v_\mathrm{h}$ \\
 & [deg] & [deg] & [Mpc] & $[\mathrm{km}/\mathrm{s}]$ & & & & & & \\
\midrule
\endhead
\midrule
\multicolumn{11}{r}{Continued on next page}\\
\endfoot
\bottomrule
\multicolumn{11}{l}{(1) \cite{ana2021};
(2) \cite{sah2002};
(3) \cite{mcq2013};
(4) \cite{li2024}; 
(5) \cite{jon2025};} \\
\multicolumn{11}{l}{(6) \cite{kar2025};
(7) \cite{fie2025};
(8) \cite{san2024};
(9) \cite{mar2018};
(10) \cite{san2022};}\\
\multicolumn{11}{l}{
(11) \cite{kor2004};
(12) \cite{baa1976};
(13) \cite{beg2008};
(14) \cite{kar2015};}\\
\multicolumn{11}{l}{(15) \cite{cro2000}; 
(16) \cite{mak2003};
(17) \cite{mak2023}; 
(18) \cite{bel2011};}\\
\multicolumn{11}{l}{(19) \cite{huc2003};
(20) \cite{ber2014}; 
(21) \cite{naz2025};
(22) Nazarova, private communication;}
\\
\multicolumn{11}{l}{(23) \cite{spr2005};
(24) \cite{doy2005};
(25) \cite{kar1998};
(26) \cite{kar2014};}
\\
\multicolumn{11}{l}{
(27) \cite{fra2009}; 
(28) \cite{lon1982}.}
\endlastfoot
WLM 	&	 0.492 	&	 -15.461 	&	 $0.98 \pm 0.03$ 	&	 $-122 \pm 2.0$ 	&	 -0.04 	&	 M31 	&	 0.43 	&	 0.47 	&	 (1) 	&	 (11) \\
NGC 55 	&	 3.723 	&	 -39.197 	&	 $2.11 \pm 0.03$ 	&	 $129 \pm 2.0$ 	&	 -0.37 	&	 N300 	&	 0.8 	&	 0.14 	&	 (1) 	&	 (11) \\
NGC 404 	&	 17.362 	&	 35.718 	&	 $2.98 \pm 0.03$ 	&	 $-50 \pm 11.0$ 	&	 -1.3 	&	 M31 	&	 $ -1.13 $ 	&	 $ -1.02 $ 	&	 (1) 	&	 (12) \\
KKH6 	&	 23.715 	&	52.092 	&	 $3.37 \pm 0.11$ 	&	 $60\pm 2.0$ 	&	 -0.06 	& Maffei2	&	0.01 	& -0.06	&	 (1) 	&	 (13) \\
{[KK2000]03} 	&	 36.186 	&	 -73.514 	&	 $2.00 \pm 0.08$ 	&	 $316 \pm 7.0$ 	&	 -1.27 	&	 MW 	&	 $<-2.88$ 	&	 $<-1.61$ 	&	 (1) 	&	 (14) \\
IC 0342 	&	 56.702 	&	 68.096 	&	 $3.28 \pm 0.18$ 	&	 $29 \pm 2.0$ 	&	 -0.08 	&	 N1569 	&	 0.36 	&	 -0.11 	&	 (2) 	&	 (15) \\
KKH37 	&	 101.940 	&	 80.124 	&	 $3.44 \pm 0.04$ 	&	 $11 \pm 7.0$ 	&	 -0.04 	&	 M81 	&	 -0.03 	&	 0.14 	&	 (1) 	&	 (16) \\
ESO 006-001 	&	 124.844 	&	 -85.143 	&	 $2.70 \pm 0.11$ 	&	 $333 \pm 4.0$ 	&	 -1.32 	&	 Circinus 	&	 -0.02 	&	 $<-0.78$ 	&	 (1) 	&	 (17) \\
UGC 4879 	&	 139.010 	&	 52.841 	&	 $1.37 \pm 0.02$ 	&	 $-25 \pm 4.0$ 	&	 -0.67 	&	 M31 	&	 0.09 	&	 -0.67 	&	 (1) 	&	 (18) \\
Leo A 	&	 149.860 	&	 30.746 	&	 $0.74 \pm 0.11$ 	&	 $24 \pm 1.0$ 	&	 -0.03 	&	 MW 	&	 0.21 	&	 0.44 	&	 (1) 	&	 (19) \\
Sex B 	&	 150.000 	&	 5.332 	&	 $1.43 \pm 0.02$ 	&	 $300 \pm 1.0$ 	&	 -0.88 	&	 MW 	&	 0.16 	&	 0.21 	&	 (1) 	&	 (19) \\
NGC 3109 	&	 150.779 	&	 -26.160 	&	 $1.34 \pm 0.06$ 	&	 $403 \pm 2.0$ 	&	 -0.33 	&	 Antlia 	&	 0.41 	&	 0.13 	&	 (1) 	&	 (11) \\
Sex A 	&	 152.753 	&	 -4.693 	&	 $1.45 \pm 0.05$ 	&	 $324 \pm 2.0$ 	&	 -0.89 	&	 MW 	&	 0.87 	&	 0.66 	&	 (1) 	&	 (11) \\
Leo P 	&	 155.437 	&	 18.089 	&	 $1.73 \pm 0.28$ 	&	 $262 \pm 3.0$ 	&	 -1.12 	&	 MW 	&	 0.2 	&	 0.17 	&	 (3) 	&	 (20) \\
NGC 3741 	&	 174.026 	&	 45.284 	&	 $3.22 \pm 0.11$ 	&	 $229 \pm 2.0$ 	&	 -0.69 	&	 M81 	&	 0.67 	&	 0.83 	&	 (1) 	&	 (13) \\
DDO 99 	&	 177.721 	&	 38.880 	&	 $2.65 \pm 0.10$ 	&	 $251 \pm 2.0$ 	&	 -0.62 	&	 N4214 	&	 0.66 	&	 0.66 	&	 (1) 	&	 (13) \\
IC 3104 	&	 184.692 	&	 -79.726 	&	 $2.36 \pm 0.02$ 	&	 $429 \pm 4.0$ 	&	 -1.12 	&	 N4945 	&	 -0.39 	&	 -1.14 	&	 (1) 	&	 (11) \\
DDO 125 	&	 186.920 	&	 43.496 	&	 $2.61 \pm 0.06$ 	&	 $206 \pm 2.0$ 	&	 -0.94 	&	 M81 	&	 -0.02 	&	 -0.29 	&	 (1) 	&	 (13) \\
KDG 162 	&	 188.757 	&	 58.386 	&	 $3.51 \pm 0.11$ 	&	 $125 \pm 1.0$ 	&	 -0.26 	&	 M81 	&	 -1.37 	&	 0.07 	&	 (1) 	&	 (21) \\
DDO 147 	&	 191.749 	&	 36.476 	&	 $3.01 \pm 0.08$ 	&	 $331 \pm 1.0$ 	&	 -0.6 	&	 N4214 	&	 0.53 	&	 0.61 	&	 (1) 	&	 (19) \\
GR 8 	&	 194.668 	&	 14.217 	&	 $2.19 \pm 0.11$ 	&	 $217 \pm 2.0$ 	&	 -1.43 	&	 MW 	&	 0.9 	&	 0.41 	&	 (1) 	&	 (13) \\
Hedgehog 	&	 200.695 	&	-20.899 	&	 $ 2.40 \pm 0.15$ 	&	 $ 370 \pm 1$ 	&  -0.78 	&	Cen A & $ <-1.94$ & $ <-0.91$ & (4) & (22) \\
UGC 8508 	&	 202.685 	&	 54.911 	&	 $2.67 \pm 0.10$ 	&	 $56 \pm 2.0$ 	&	 -0.79 	&	 M81 	&	 0.16 	&	 0.08 	&	 (1) 	&	 (13) \\
DDO 181 	&	 204.974 	&	 40.739 	&	 $3.10 \pm 0.04$ 	&	 $214 \pm 1.7$ 	&	 -0.87 	&	 N4736 	&	 0.33 	&	 0.13 	&	 (1) 	&	 (13) \\
DDO 183 	&	 207.711 	&	 38.019 	&	 $3.31 \pm 0.05$ 	&	 $188 \pm 1.7$ 	&	 -0.79 	&	 N4736 	&	 0.30 	&	 0.12 	&	 (1) 	&	 (13) \\
KKH 86 	&	 208.640 	&	 4.244 	&	 $2.61 \pm 0.33$ 	&	 $287 \pm 1.0$ 	&	 -1.38 	&	 CenA 	&	 -0.32 	&	 -0.26 	&	 (1) 	&	 (19) \\
UGC 08833 	&	 208.702 	&	 35.838 	&	 $3.25 \pm 0.06$ 	&	 $221 \pm 1.7$ 	&	 -0.89 	&	 N4736 	&	 0.10 	&	 -0.03 	&	 (1) 	&	 (13) \\
KK 230 	&	 211.794 	&	 35.061 	&	 $2.21 \pm 0.23$ 	&	 $63 \pm 2.0$ 	&	 -1.34 	&	 M81 	&	 0.4 	&	 0.50 	&	 (1) 	&	 (13) \\
DDO 187 	&	 213.985 	&	 23.055 	&	 $2.30 \pm 0.04$ 	&	 $160 \pm 2.0$ 	&	 -1.49 	&	 MW 	&	 0.32 	&	 0.37 	&	 (1) 	&	 (13) \\
DDO 190 	&	 216.181 	&	 44.526 	&	 $2.83 \pm 0.04$ 	&	 $150 \pm 2.0$ 	&	 -1.18 	&	 M81 	&	 0.19 	&	 -0.08 	&	 (1) 	&	 (23) \\
ESO 274-001 	&	 228.556 	&	 -46.809 	&	 $2.79 \pm 0.12$ 	&	 $524 \pm 18.0$ 	&	 -0.51 	&	 CenA 	&	 0.09 	&	 -0.27 	&	 (1) 	&	 (24) \\
KKR 25 	&	 243.450 	&	 54.371 	&	 $1.91 \pm 0.01$ 	&	 $-79 \pm 8.0$ 	&	 -1.03 	&	 M31 	&	 -1.46 	&	 -1.47 	&	 (1) 	&	 (9) \\
IC 4662 	&	 266.788 	&	 -64.641 	&	 $2.55 \pm 0.02$ 	&	 $302 \pm 3.0$ 	&	 -1.24 	&	 CenA 	&	 0.27 	&	 -0.15 	&	 (1) 	&	 (11) \\
NGC 6789 	&	 289.175 	&	 63.971 	&	 $3.55 \pm 0.04$ 	&	 $-140 \pm 9.0$ 	&	 -1.32 	&	 M81 	&	 -0.18 	&	 $<-1.14$ 	&	 (1) 	&	 (25) \\
Sag dIrr 	&	 292.496 	&	 -17.679 	&	 $1.08 \pm 0.04$ 	&	 $-79 \pm 1.0$ 	&	 -0.5 	&	 MW 	&	 0.7 	&	 0.69 	&	 (1) 	&	 (11) \\
Pavo 	&	 298.750 	&	 -61.072 	&	 $2.16 \pm 0.08$ 	&	 $224 \pm 4.0$ 	&	 -1.41 	&	 MW 	&	 0.21 	&	 -0.07 	&	 (5) 	&	 (5) \\
DDO 210 	&	 311.716 	&	 -12.848 	&	 $0.98 \pm 0.06$ 	&	 $-140 \pm 2.0$ 	&	 -0.35 	&	 M31 	&	 -0.28 	&	 0.01 	&	 (1) 	&	 (13) \\
IC 5152 	&	 330.673 	&	 -51.296 	&	 $1.96 \pm 0.04$ 	&	 $122 \pm 2.0$ 	&	 -1.2 	&	 N253 	&	 0.1 	&	 -0.37 	&	 (1) 	&	 (11) \\
KK 258 	&	 340.183 	&	 -30.800 	&	 $2.24 \pm 0.03$ 	&	 $92 \pm 5.0$ 	&	 -0.91 	&	 N253 	&	 -1.28 	&	 $<-1.08$ 	&	 (1) 	&	 (26) \\
Tucana 	&	 340.457 	&	 -64.419 	&	 $0.92 \pm 0.01$ 	&	 $194 \pm 4.0$ 	&	 -0.29 	&	 MW 	&	 -2.3 	&	 $<-0.84$ 	&	 (1) 	&	 (27) \\
UGCA 438 	&	 351.616 	&	 -32.389 	&	 $2.22 \pm 0.02$ 	&	 $62 \pm 8.0$ 	&	 -0.47 	&	 N55 	&	 0.12 	&	 -0.01 	&	 (1) 	&	 (28) \\
KKH 98 	&	 356.393 	&	 38.718 	&	 $2.58 \pm 0.03$ 	&	 $-132 \pm 2.0$ 	&	 -1.02 	&	 M31 	&	 0.46 	&	 0.19 	&	 (1) 	&	 (13) \\
\hline
Sculptor B 	&	 16.712 	&	 -35.079 	&	 $2.49 \pm 0.25$ 	&	 - 	&	 -0.36 	&	 N0253 	&	 -1.84 	&	 $<-0.04$ 	&	 (8) 	&	 - \\
Sculptor A 	&	 17.128 	&	 -36.065 	&	 $1.35 \pm 0.15$ 	&	 - 	&	 -0.67 	&	 M31 	&	 -1.63 	&	 $<-0.12$ 	&	 (8) 	&	 - \\
DoI 	&	 17.918 	&	 34.601 	&	 $3.31 \pm 0.20$ 	&	 - 	&	 -1.42 	&	 N1313 	&	 -1.51 	&	 - 	&	 (9) 	&	 - \\
Hydrus A 	&	 56.190 	&	 -70.354 	&	 $3.39 \pm 0.20$ 	&	 - 	&	 -1.42 	&	 N1313 	&	 -1.51 	&	 - 	&	 (7) 	&	 - \\
SMDG0956+82 	&	 149.731 	&	 82.890 	&	 $2.60 \pm 0.78$ 	&	 $-63 \pm 10$ 	&	 -0.39 	&	 M81 	&	 0.26 	&	 - 	&	 (6) 	&	 (6) \\
Dw 1558+67 	&	 239.695 	&	 67.858 	&	 $3.10 \pm 0.93$ 	&	 $-25 \pm 10$ 	&	 -0.83 	&	 M81 	&	 0.24 	&	 - 	&	 (6) 	&	 (6) \\
Dw 1559+46 	&	 239.761 	&	 46.394 	&	 $3.40 \pm 1.02$ 	&	 $77 \pm 1$ 	&	 -1.40 	&	 M81 	&	 - 	&	 - 	&	 (6) 	&	 (21) \\
Dw 1645+46 	&	 251.452 	&	 46.790 	&	 $2.90 \pm 0.87$ 	&	 $-21 \pm 10$ 	&	 -1.42 	&	 M81 	&	 0.07 	&	 - 	&	 (6) 	&	 (6) \\
Dw 1907+63 	&	 286.811 	&	 63.381 	&	 $2.40 \pm 0.50$ 	&	 $-147 \pm 10.0$ 	&	 -1.14 	&	 M81 	&	 0.65 	&	 - 	&	 (6) 	&	 (6) \\
Tucana B 	&	 341.752 	&	 -58.408 	&	 $1.41 \pm 0.36$ 	&	 - 	&	 -0.85 	&	 MW 	&	 -1.38 	&	 $<-0.08$ 	&	 (10) 	&	 - \\
\end{longtable}

\normalsize

\small
\begin{longtable}{@{}lrrrrrc@{}}
\caption{Properties of unbound galaxies within $d_\mathrm{cg} \in \left[ 3.5, 5.0\right]$~Mpc \revision{from the Local Group barycentre}.\label{tab:bigtable2}}\\
\toprule
Name & RA & Dec & $d_{\mathrm{g}}$ & $v_\mathrm{h}$ & $\Theta_1$ & MD \\
 & [deg] & [deg] & [Mpc] & $[\mathrm{km}/\mathrm{s}]$ & & \\
\midrule
\endfirsthead
\caption[]{(continued)}\\
\toprule
Name & RA & Dec & $d_{\mathrm{g}}$ & $v_\mathrm{h}$ & $\Theta_1$ & MD \\
 & [deg] & [deg] & [Mpc] & $[\mathrm{km}/\mathrm{s}]$ & & \\
\midrule
\endhead
\midrule
\multicolumn{7}{r}{Continued on next page}\\
\endfoot
\bottomrule
\endlastfoot
NGC0059 	&	 3.855 	&	 -21.444 	&	 $4.90 \pm 0.03$ 	&	 $361 \pm 2$ 	&	 -0.37 	&	 N0253 \\
DDO226 	&	 10.766 	&	 -22.250 	&	 $4.92 \pm 0.13$ 	&	 $359 \pm 2$ 	&	 -0.27 	&	 N0253 \\
UGC00685 	&	 16.843 	&	 16.684 	&	 $4.81 \pm 0.02$ 	&	 $156 \pm 2$ 	&	 -1.51 	&	 N0253 \\
KKH5 	&	 16.885 	&	 51.440 	&	 $5.30 \pm 0.17$ 	&	 $61 \pm 8$ 	&	 -0.33 	&	 Maffei2 \\
NGC0625 	&	 23.771 	&	 -41.436 	&	 $4.02 \pm 0.03$ 	&	 $395 \pm 18$ 	&	 -0.33 	&	 N0253 \\
ESO245-005 	&	 26.265 	&	 -43.598 	&	 $4.57 \pm 0.06$ 	&	 $393 \pm 1$ 	&	 -0.73 	&	 N0253 \\
UGC01281 	&	 27.385 	&	 32.593 	&	 $5.27 \pm 0.01$ 	&	 $157 \pm 2$ 	&	 -0.46 	&	 Dw0149+323 \\
KK17 	&	 30.041 	&	 28.832 	&	 $5.01 \pm 0.05$ 	&	 $168 \pm 2$ 	&	 -0.96 	&	 N0784 \\
NGC0784 	&	 30.320 	&	 28.844 	&	 $5.37 \pm 0.02$ 	&	 $193 \pm 1$ 	&	 -1.20 	&	 Maffei2 \\
Cas1 	&	 31.533 	&	 69.010 	&	 $4.51 \pm 0.45$ 	&	 $35 \pm 1$ 	&	 -0.30 	&	 Maffei2 \\
UGC01703 	&	 33.233 	&	 32.814 	&	 $4.31 \pm 0.03$ 	&	 $40 \pm 20$ 	&	 -1.07 	&	 Maffei2 \\
KKH18 	&	 45.775 	&	 33.694 	&	 $4.79 \pm 0.13$ 	&	 $216 \pm 1$ 	&	 -0.98 	&	 Maffei2 \\
NGC1313 	&	 49.564 	&	 -66.498 	&	 $4.31 \pm 0.03$ 	&	 $470 \pm 18$ 	&	 -0.68 	&	 KK27 \\
ESO059-001 	&	 112.830 	&	 -68.186 	&	 $4.63 \pm 0.03$ 	&	 $530 \pm 3$ 	&	 -1.66 	&	 CIRCINUS \\
NGC2915 	&	 141.548 	&	 -76.626 	&	 $4.29 \pm 0.03$ 	&	 $467 \pm 18$ 	&	 -1.09 	&	 CIRCINUS \\
UGC06456 	&	 172.002 	&	 78.991 	&	 $4.63 \pm 0.04$ 	&	 $-94 \pm 2$ 	&	 -0.19 	&	 M81 \\
UGC06541 	&	 173.371 	&	 49.238 	&	 $4.23 \pm 0.12$ 	&	 $249 \pm 2$ 	&	 -0.64 	&	 N4736 \\
UGC06757 	&	 176.746 	&	 61.335 	&	 $4.61 \pm 0.31$ 	&	 $88 \pm 1$ 	&	 -0.41 	&	 M81 \\
KK109 	&	 176.797 	&	 43.672 	&	 $4.51 \pm 0.17$ 	&	 $211 \pm 2$ 	&	 -0.32 	&	 N4736 \\
NGC4068 	&	 181.010 	&	 52.589 	&	 $4.39 \pm 0.02$ 	&	 $210 \pm 2$ 	&	 -0.48 	&	 N4736 \\
Corvus A 	&	 183.690 	&	 -16.397 	&	 $3.34 \pm 0.07$ 	&	 $523 \pm 2.0$ 	&	 -0.89 	&	 Cen A  \\
MCG+09-20-131 	&	 183.945 	&	 52.388 	&	 $4.61 \pm 0.09$ 	&	 $159 \pm 2$ 	&	 -0.43 	&	 N4736 \\
UGC07298 	&	 184.119 	&	 52.227 	&	 $4.19 \pm 0.13$ 	&	 $174 \pm 2$ 	&	 -0.35 	&	 N4736 \\
NGC4236 	&	 184.180 	&	 69.466 	&	 $4.41 \pm 0.04$ 	&	 $-3 \pm 0$ 	&	 -0.16 	&	 M81 \\
NGC4395 	&	 186.458 	&	 33.546 	&	 $4.76 \pm 0.01$ 	&	 $313 \pm 17$ 	&	 -0.12 	&	 N4736 \\
UGCA292 	&	 189.667 	&	 32.767 	&	 $3.85 \pm 0.18$ 	&	 $308 \pm 1$ 	&	 -0.16 	&	 N4736 \\
Dw1245+6158 	&	 191.454 	&	 61.969 	&	 $4.72 \pm 0.26$ 	&	 $68 \pm 40$ 	&	 -0.70 	&	 M81 \\
NGC4736 	&	 192.723 	&	 41.119 	&	 $4.41 \pm 0.04$ 	&	 $308 \pm 8$ 	&	 -0.13 	&	 N4449 \\
NGC4826 	&	 194.184 	&	 21.685 	&	 $4.41 \pm 0.02$ 	&	 $409 \pm 8$ 	&	 -0.92 	&	 N4736 \\
DDO165 	&	 196.612 	&	 67.704 	&	 $4.83 \pm 0.02$ 	&	 $31 \pm 1$ 	&	 -0.64 	&	 N4236 \\
UGC08245 	&	 197.143 	&	 78.937 	&	 $4.72 \pm 0.02$ 	&	 $-26 \pm 3$ 	&	 -0.58 	&	 M81 \\
NGC5204 	&	 202.402 	&	 58.418 	&	 $4.59 \pm 0.23$ 	&	 $201 \pm 2$ 	&	 -0.88 	&	 N4736 \\
NGC5238 	&	 203.678 	&	 51.614 	&	 $4.51 \pm 0.02$ 	&	 $229 \pm 1$ 	&	 -0.41 	&	 N4736 \\
UGC08638 	&	 204.831 	&	 24.776 	&	 $4.29 \pm 0.03$ 	&	 $276 \pm 2$ 	&	 -0.16 	&	 N4826 \\
dw1408-0802 & 212.216 &  -8.038 & $3.79 \pm 0.80$ & $399 \pm 5$ & -0.50 & CenA \\ 
UGCA442 	&	 355.942 	&	 -31.959 	&	 $4.37 \pm 0.07$ 	&	 $267 \pm 2$ 	&	 -0.30 	&	 N0253 \\
\hline
UGC07596 	&	 187.141 	&	 8.639 	&	 $4.6 \pm 1.15$ 	&	 $565 \pm 6$ 	&	 -0.68 	&	 N4826 \\
LV J1313+1003 	&	 198.447 	&	 10.053 	&	 $3.78 \pm 0.94$ 	&	 $472 \pm 24$ 	&	 -0.57 	&	 N4826 \\
AGC 239141 	&	 199.420 	&	 35.466 	&	 $3.75 \pm 1.13$ 	&	 $326 \pm 0$ 	&	 -0.19 	&	 N4736 \\
Dw 1735+57 	&	 263.894 	&	 57.813 	&	 $4.60 \pm 1.38$ 	&	 $43 \pm 1$ 	&	 -1.56 	&	 MW \\
Dw 1940+64 	&	 295.231 	&	 64.759 	&	 $3.80 \pm 1.14$ 	&	 $-59 \pm 10$ 	&	 -1.37 	&	 M81 \\
\end{longtable}

\begin{table*}[h]
\centering
\caption{Basic parameters of the nearest galaxy groups as determined in \protect\cite{kar2021}.} 
\label{tab:host_galaxies}
\begin{tabular}{lrrrcc} 
\hline
Name& $d_{MW}$ & $n_\mathrm{v}$ & $\sigma_\mathrm{v}$ & $M_\mathrm{p}\pm \Delta M_\mathrm{p}$ & $R_\mathrm{vir}$ \\ \hline
    & $\left[ \mathrm{Mpc}\right]$      &       & $\left[ \mathrm{km}/\mathrm{s}\right]$& $[ 10^{12}M_{\odot}]$& $\left[ \mathrm{kpc} \right]$\\ \hline
    Milky Way & 0 & 45 & 109& 1.18$\pm$0.18 & \multirow{2}{*}{305$^\dagger$}\\
    M\,31     &0.78 & 51& 113& 1.69$\pm$0.25& \\
    NGC\,253 & 3.70& 7& 42& 0.81$\pm$0.25&200\\
    IC\,342& 3.28& 8& 73& 1.59$\pm$0.80&246\\
    M\,81& 3.70& 31& 123& 3.10$\pm$0.84& 313\\
    M\,94& 4.41&15& 68& 2.40$\pm$0.81& 288\\
    M\,64 & 4.41& 3& 81& 1.07$\pm$0.92 &220\\
    Cen\,A& 3.68 & 34&124 & 4.67$\pm$1.37& 359\\
    M\,83&4.90& 10& 61& 1.07$\pm$0.27&220\\ 
    \hline
    \end{tabular}
\\ $^\dagger$ virial radius calculated for the Local Group.
\end{table*}

\normalsize

\newpage

\section{Visualisations of the data and the results}
\label{app:visualisations}

\begin{figure*}[h!]
\includegraphics[width=0.45\textwidth]{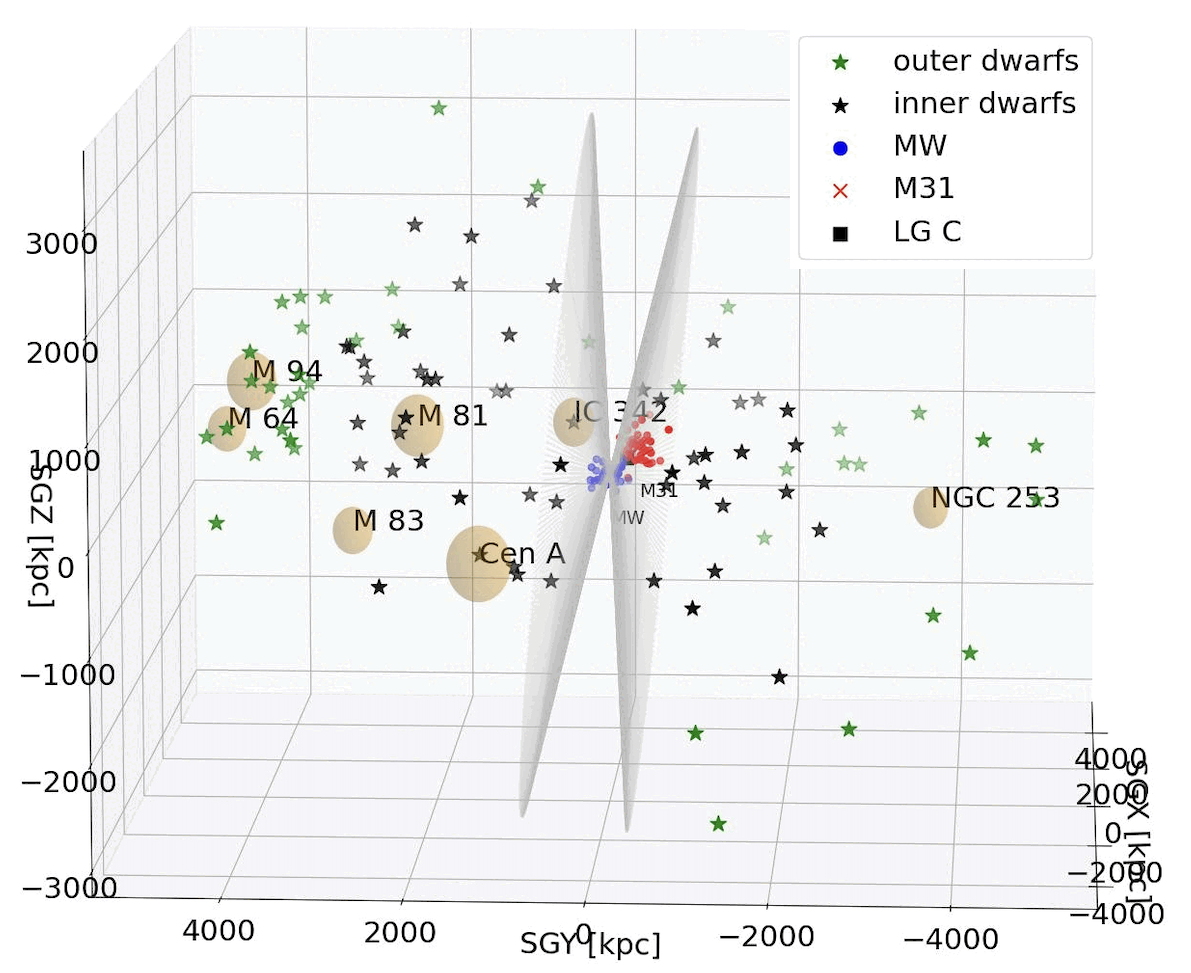} \hfill
\includegraphics[width=0.49\textwidth]{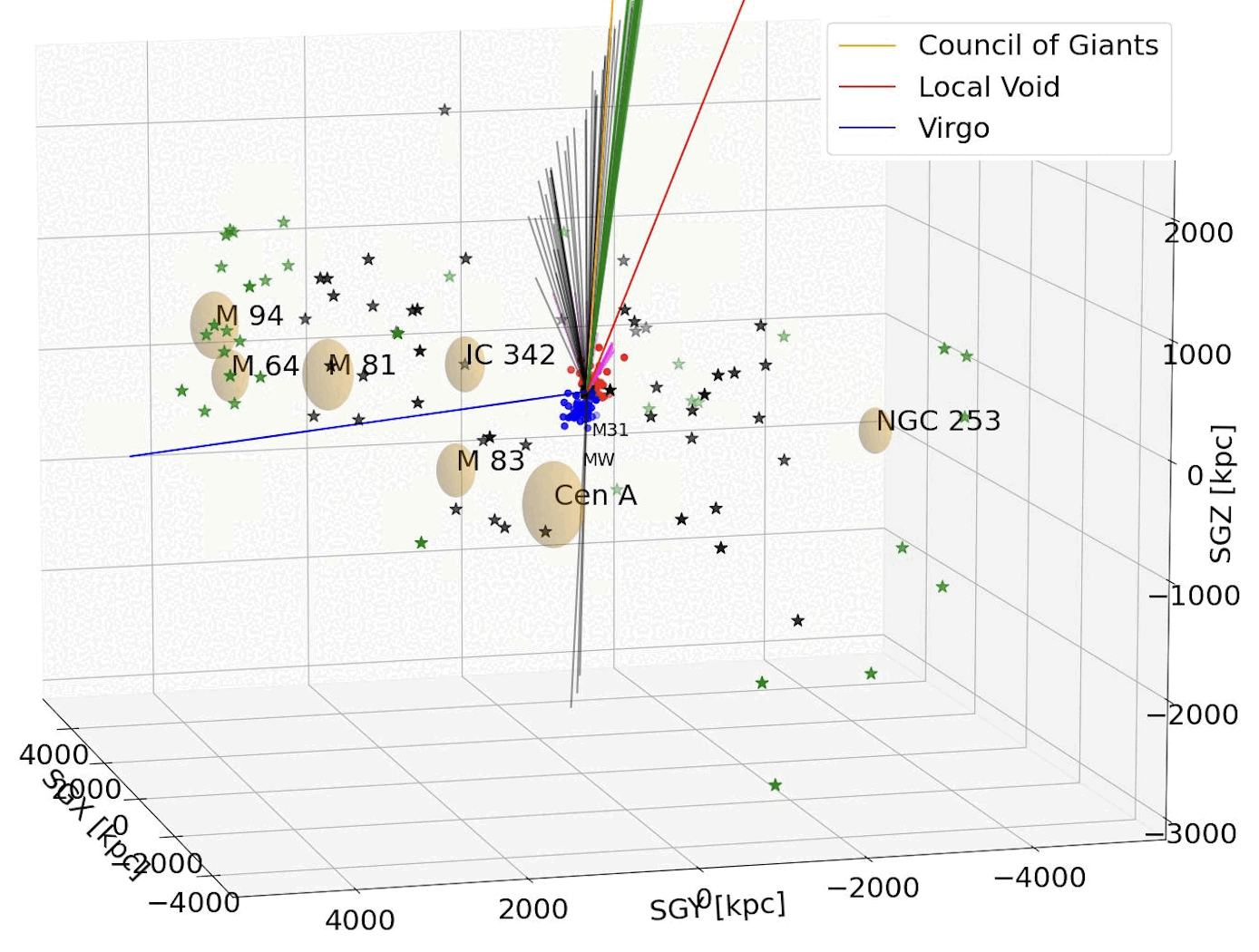}
\caption{Three-dimensional plots (animations online). Left: our dataset as listed in Tables~\ref{tab:bigtable} (``inner dwarfs"), \ref{tab:bigtable2} (``outer dwarfs"), and \ref{tab:host_galaxies} (labelled by their name and depicted as orange spheres with radius $r_\mathrm{vir}$). Right: Orientations normal to the planes of largest variance as determined by a Singular Value Decomposition of the locations of all galaxies within a volume of growing radius (magenta lines depict orientations for volumes with radii $0.5~\text{Mpc} < r < 1.0$~Mpc, black lines depict orientations for volumes with $1.0~\text{Mpc} < r < 3.5$~Mpc, green lines depict orientations $3.5~\text{Mpc} < r < 5.0$~Mpc. For comparison, the directions towards Virgo (blue) and the Local Void (red) are also shown, as well as the orientation normal to the plane in which the Council of Giants is located (orange).}
\label{fig:3d}
\end{figure*}

\begin{figure*}
\includegraphics[width=0.49\textwidth]{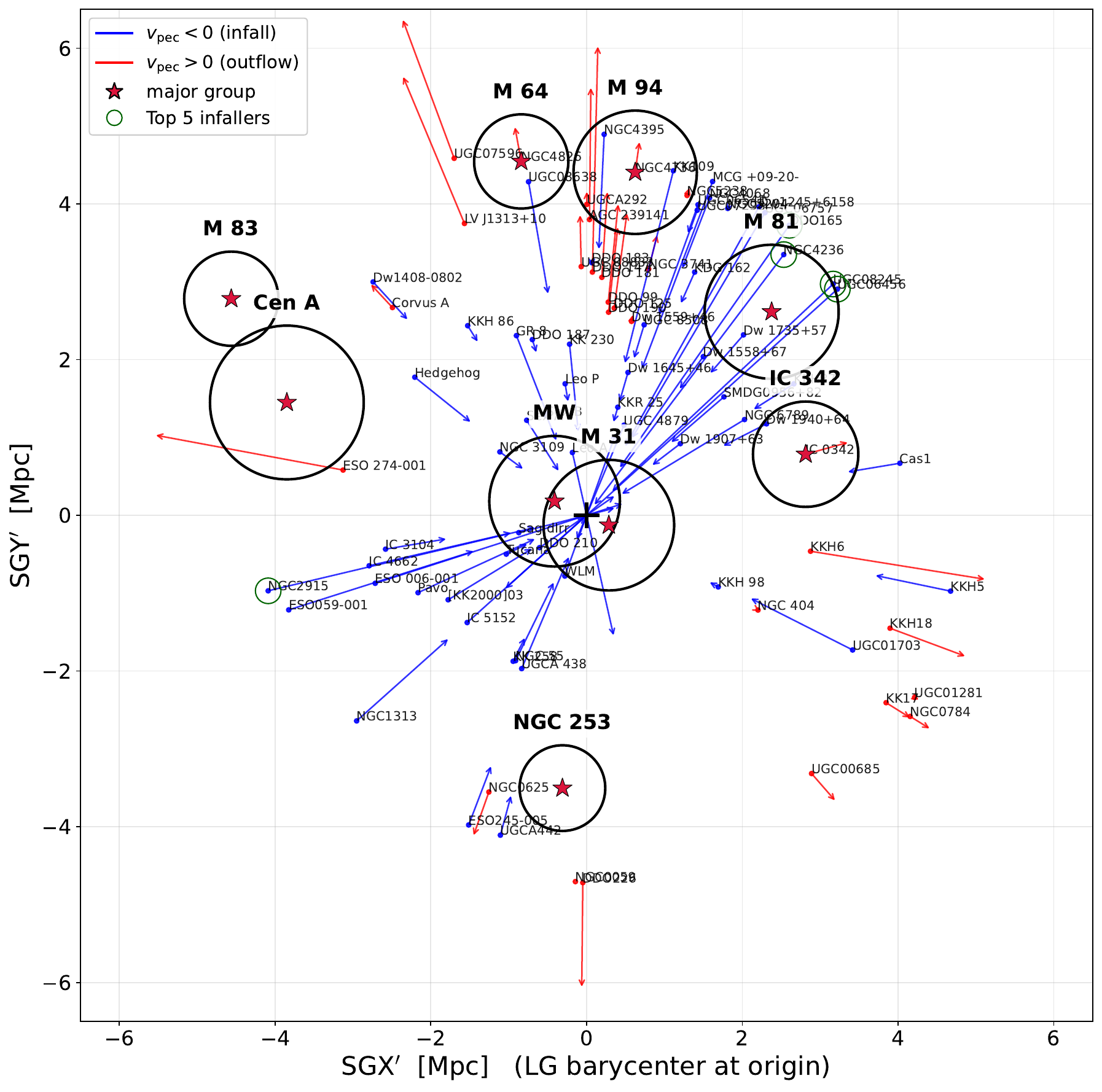} \hfill
\includegraphics[width=0.49\textwidth]{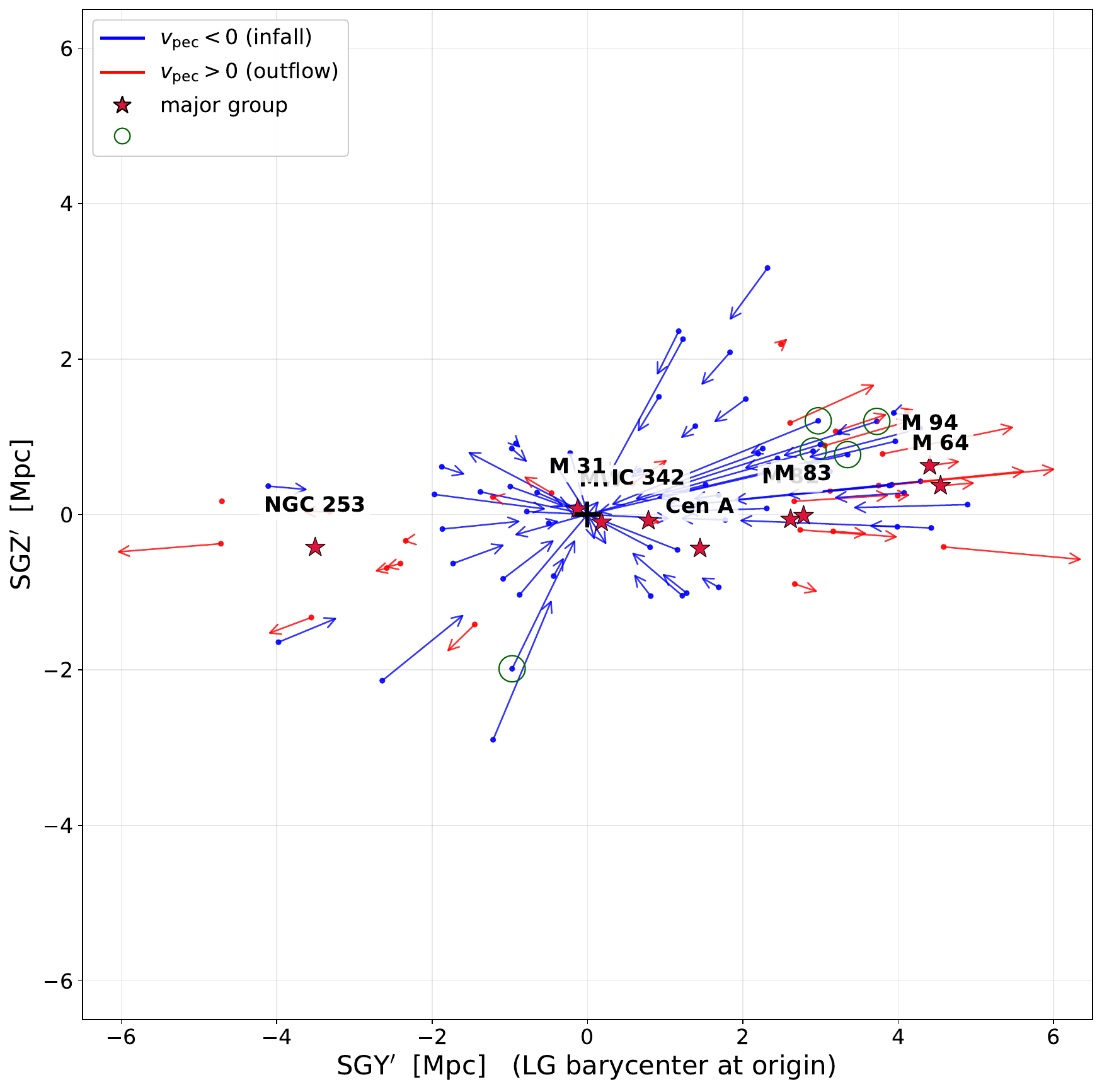}
\caption{Peculiar velocity projections of all galaxies in Tables~\ref{tab:bigtable} and \ref{tab:bigtable2} in the supergalactic coordinate system, but with the Local Group barycentre at the origin. Lengths of the arrows indicate the magnitude and colours the direction of the peculiar velocities, blue for local infall and red for cosmic outflow. The major neighbouring galaxy groups are marked by crimson stars and surrounded by circles of radius 3 $r_\mathrm{vir}$ as their zero-velocity turnaround radii.}
\label{fig:vectorplot_dipole}
\end{figure*}

Apart from the two-dimensional slices, we also provide three-dimensional animations to show the full spatial configuration space of the data set. 
Fig.~\ref{fig:3d} (left) shows one frame from the animation that shows the full dataset and the zone of avoidance, as detailed in Section~\ref{sec:data}. 
Fig.~\ref{fig:3d} (right) shows a frame from the animation that visualises the change in the orientations of the planar galaxy configuration for an increasing volume of radius $0.5~\text{Mpc} < r < 5$~Mpc, as detailed in Section~\ref{sec:embedding}.
Fig.~\ref{fig:vectorplot_dipole} shows a two-dimensional visualisation of all peculiar velocities of the isolated galaxies in Tables~\ref{tab:bigtable} and \ref{tab:bigtable2} to sketch the amplitudes and directions of their motion.

\begin{figure}
\centering
\begin{minipage}[b]{.47\textwidth}
  \centering
\includegraphics[width=\linewidth]{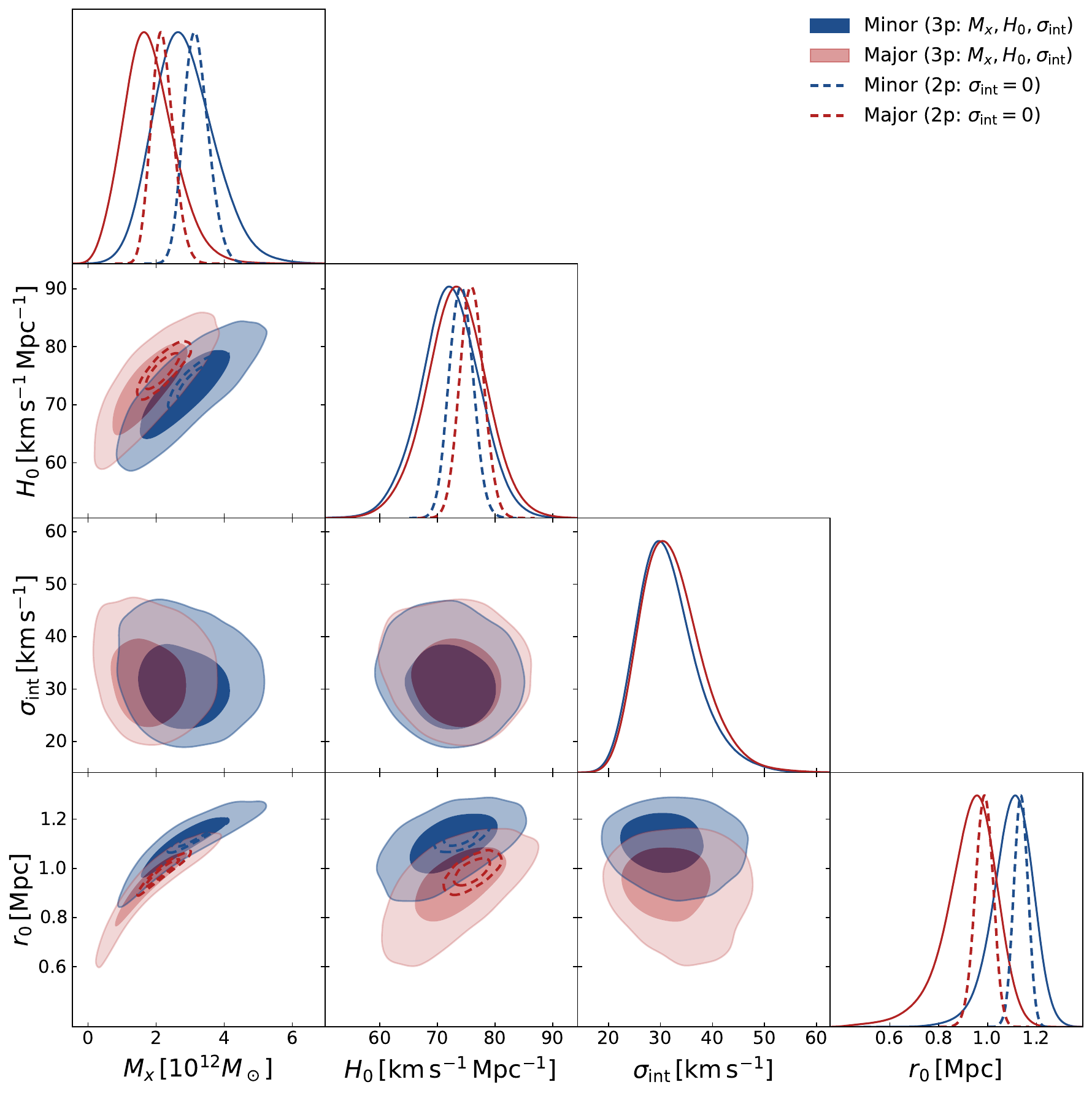}
\caption{\revision{Corner plot of posterior probability distributions} as inferred for the minor (blue) and major (red) infall models only fitting for the \revision{excess} mass $\revision{M_\mathrm{x}}$ and the Hubble constant $H_0$ (dashed lines) or including an overall scatter motion $\sigma_\mathrm{is}$ (solid lines) with $d_{\mathrm{c}g} \in [0.75, 2.75]$~Mpc. Inner and outer contours mark the 1-$\sigma$ and 2-$\sigma$ \revision{credible regions}.} 
\label{fig:posterior_simple}
\end{minipage}%
\hfill
\begin{minipage}[b]{.47\textwidth}
\includegraphics[width=\linewidth]{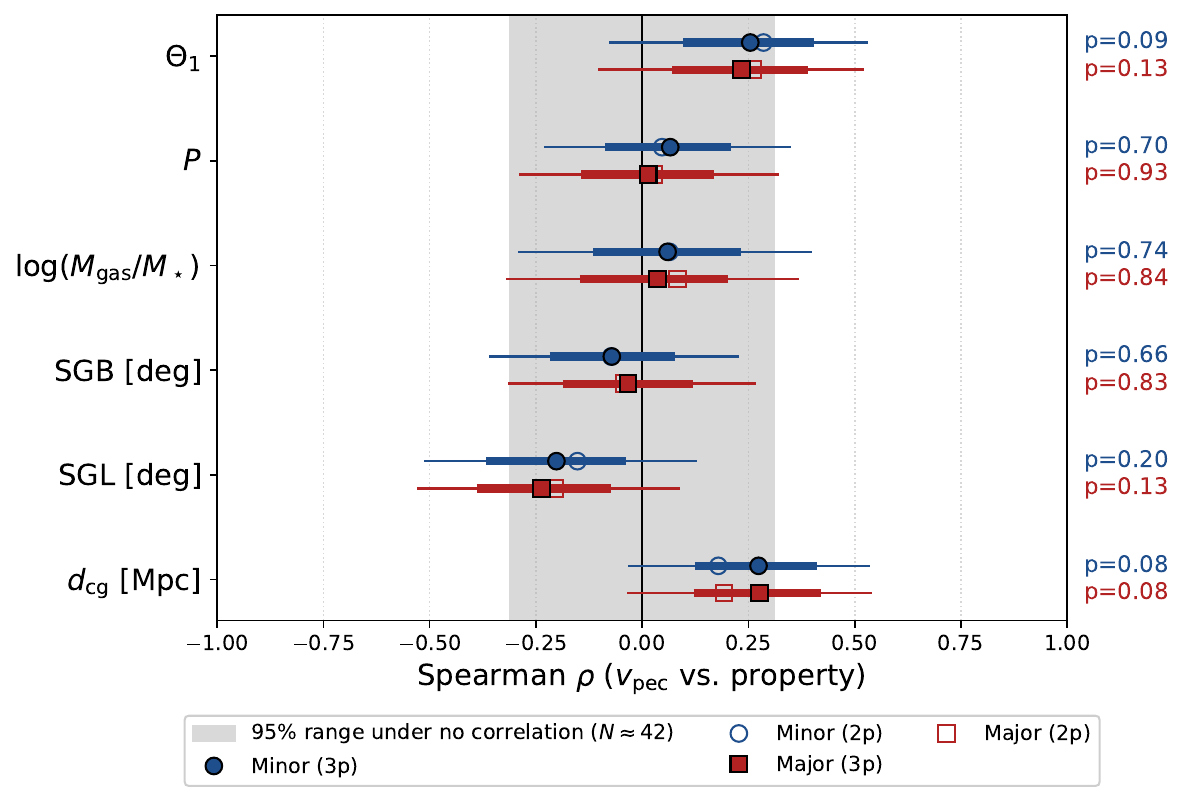}
\caption{\revision{Spearman correlation coefficient, $\rho$, between the peculiar velocities and galaxy properties for the 42 galaxies in Table~\ref{tab:bigtable}. The peculiar velocities are calculated from the two-parameter fit with $H_0$ and $M_\mathrm{x}$ (2p) and the three-parameter fit of Table~\ref{tab:fit_results} (3p). $p$-values indicate the likelihood that the properties are uncorrelated to the peculiar velocities ($\rho=0$). No significant correlation is found.}}
    \label{fig:spearman}
\end{minipage}
\end{figure}
\vfill
\begin{figure*}[b!]
\centering
\includegraphics[width=0.8\linewidth]{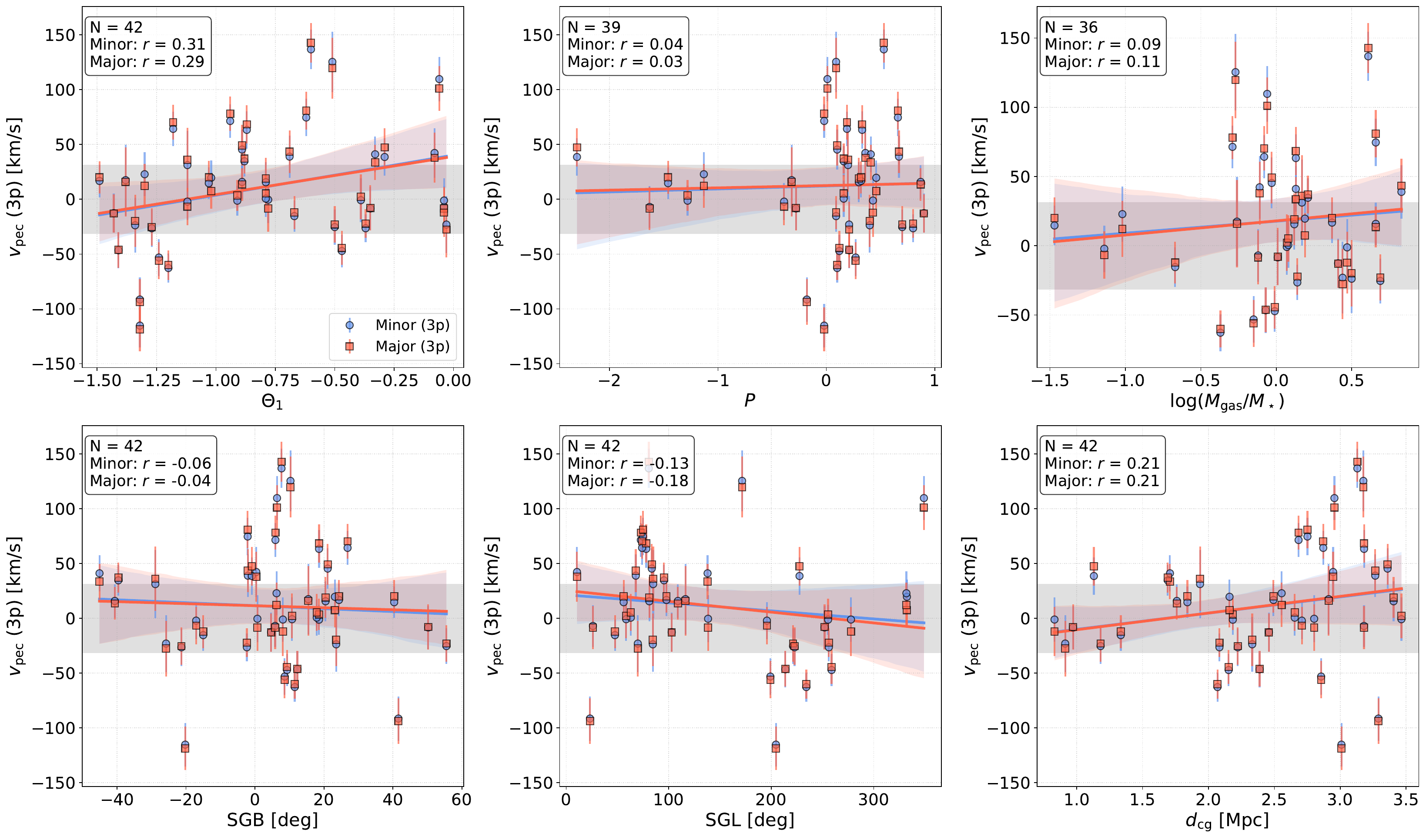}
\caption{Peculiar velocities, $v_{\rm pec}$, of nearby isolated galaxies as a function of various physical and spatial parameters: isolation index, $\Theta_1 <0$, specific star formation rate, $P$, relative gas mass, $\log (M_\mathrm{gas}/M_\star)$, supergalactic latitude, SGB, supergalactic longitude, SGL, and distance from the Local Group barycentre, $d_{\mathrm{c}g}$. Velocities based on the minor infall and major infall models on top of the Hubble flow fit from \revision{Table~\ref{tab:fit_results} for the three-parameter fit} are marked with blue circles and red squares, respectively. Solid lines represent the linear regression fits for each model, accompanied by shaded regions indicating the 95\% confidence intervals. The Pearson correlation coefficient, $r$, for each relation is displayed in the upper-corner of each panel.}
    \label{fig:v_pec_correlation}
\end{figure*}

\newpage
\begin{table*}
\centering
\caption{\revision{Local Group velocity $\mathbf{v}_\mathrm{LG}$ from galaxies with $d_\mathrm{cg}\le 5$~Mpc via the dipole fit $v_g = v_\mathrm{HF}(d_g) - \hat{\boldsymbol{r}}_g\cdot\mathbf{v}_\mathrm{LG}$, Eq.~(7) of \cite{tul2008}.}}
\label{tab:LG_bulkflow}
\begin{tabular}{llcccccc}
\hline
Infall & Monopole & $N$ & $H_0$ & $|v_\mathrm{LG}|$ & SGL & SGB & $p$-value \\
model  & $v_\mathrm{HF}$ & & [km/s/Mpc] & [km/s] & [deg] & [deg] & \\
\hline
Minor & Tully Eq.~(7) & 78 & 67 (fixed) & $31^{+18}_{-14}$ & $191^{+96}_{-81}$ & $+51^{+23}_{-70}$ & 0.84 \\
Minor & Tully Eq.~(7) & 78 & 63.8±2.4 & $32^{+18}_{-14}$ & $204^{+76}_{-46}$ & $+44^{+25}_{-62}$ & 0.76 \\
Minor & Baushev $H_0 d$ & 78 & $72.2^{+5.2}_{-5.0}$ & $35^{+21}_{-15}$ & $87^{+108}_{-77}$ & $+51^{+24}_{-69}$ & 0.80 \\
Minor & Baushev & 78 & $72.2^{+5.2}_{-5.0}$ & $24^{+15}_{-10}$ & $21^{+137}_{-110}$ & $+27^{+36}_{-64}$ & 0.97 \\
\hline
Major & Tully Eq.~(7) & 78 & 67 (fixed) & $26^{+14}_{-11}$ & $226^{+101}_{-57}$ & $+38^{+31}_{-72}$ & 0.85 \\
Major & Tully Eq.~(7) & 78 & 66.0±2.4 & $27^{+14}_{-11}$ & $227^{+92}_{-52}$ & $+36^{+31}_{-67}$ & 0.82 \\
Major & Baushev $H_0 d$ & 78 & $73.3^{+5.1}_{-5.2}$ & $30^{+17}_{-13}$ & $18^{+121}_{-121}$ & $+42^{+29}_{-73}$ & 0.93 \\
Major & Baushev & 78 & $73.3^{+5.1}_{-5.2}$ & $24^{+14}_{-10}$ & $350^{+60}_{-131}$ & $+19^{+41}_{-63}$ & 0.97 \\
\hline
\hline
 & Tully Eq.~(7) & 158 & 67 (fixed) & $66\pm24$ & $150\pm37$ & $+53\pm20$ & -- \\
\hline
\end{tabular}
\\
\revision{The monopole $v_\mathrm{HF}$ is varied from a pure Hubble law ($H_0 d_g$) using $H_0$ from the Hubble flow fit or the three-parameter Hubble flow fit from Table~\ref{tab:fit_results}. Results are given as medians with 16th-84th percentile bootstrap (and posterior) intervals, $p$-values are determined with respect to the null hypothesis that $\boldsymbol{v}_\mathrm{LG} = 0$. For comparison, the results by \citet{tul2008} use 158 galaxies with distances $1.1<d<7$~Mpc from us.}
\end{table*}

\begin{table*}
\centering
\caption{Comparison of our results with prior literature.}
\label{tab:discussion}
\begin{tabular}{lccccccc}
\hline 
Reference	&	$n_\mathrm{gal}$	&	$d_\mathrm{max}$	&	Infall	&	Hubble	&	$H_0$	& 	\revision{$M(r_0)$}	&	$\sigma_\mathrm{v}$	\\
	&		&	[Mpc]	&	model	&	fit	&	[km/s/Mpc] & $[10^{12} M_\odot]$	&	[km/s]	\\
\hline 
\multirow{2}{*}{This work (\revision{2 params.})}	&	16	&	2.56	&	minor	&	(1)	&	$67.7^\dagger$	&	$2.37^{+0.46}_{-0.42}$	&	24	\\
	&	16	&	2.56	&	major	&	(1)	&	$67.7^\dagger$	&	$1.33^{+0.40}_{-0.38}$	&	26	\\
\multirow{2}{*}{This work (\revision{3 params.})}	&	16	&	2.56	&	minor	&	(1)	&	$73.8^{+5.5}_{-5.6}$	&	$3.11^{+0.89}_{-0.66}$	&	23	\\
	&	16	&	2.56	&	major	&	(1)	&	$73.9 \pm 5.7$	&	$1.89^{+0.81}_{-0.66}$	&	25	\\
\hline
\multirow{2}{*}{This work (\revision{3 params.})}	&	25	&	2.75	&	minor	&	(1)	&	$72.2^{+5.2}_{-5.0}$	&	$3.02^{+1.04}_{-0.90}$	&	31	\\
	&	25	&	2.75	&	major	&	(1)	&	$73.3^{+5.1}_{-5.2}$	&	$1.91^{+0.88}_{-0.74}$	&	32	\\
\multirow{2}{*}{This work (Fig.~\ref{fig:dmax_dependence}, 3 params.)}	&	32	&	3.0	&	minor	&	(1)	&	$78.5\pm 4.8$	&	$3.80^{+1.25}_{-1.09}$ &	38	\\
	&	32	&	3.0	&	major	&	(1)	&	$79.4\pm 4.7$	& $2.53^{+1.07}_{-0.95}$ &	38	\\
\hline
\multirow{2}{*}{This work (using ref.~4, 3 params.)}    &   25  &   2.75 &   minor   &   (4) &   $64.5 \pm 5.1$    &  $2.37^{+0.89}_{-0.73}$ &   31   \\
    &   25  &   2.75 &   major   &   (4) &   $63.5^{+5.2}_{-5.1}$ &  $1.42^{+0.71}_{-0.55}$  &  31  \\
\multirow{2}{*}{This work (comparison fit to ref.~4, 3 params.)}    &   32  &   3.0 &   minor   &   (4) &   $69.4^{+4.9}_{-4.8}$    &  $2.91^{+1.07}_{-0.89}$ &  37    \\
    &   32  &   3.0 &   major   &   (4) &   $68.0\pm 4.8$ &  $1.83^{+0.86}_{-0.68}$  &   38 \\
\hline
\hline
\cite{pei2008}  &   42$^\#$  &   2.3 &   minor   &   (2) &   $73 \pm 4$  &   $2.4 \pm 0.8$   & 38 \\
\cite{kar2009}	&	30	&	3.0	&	projection 
&	(3)	&	$78 \pm 2$	&	$1.9 \pm 0.2$	&	25	\\
\cite{pen2014}	& 	30	&	3.0	&	projection	&	(4)	&	$67 \pm 5$	&	$2.3 \pm 0.7$	&	$50 \pm 4$	\\
\cite{kas2018}	&	14	&	2.5	&	minor	&	(2)	& 	$79\pm 3$	&	$1.7\pm 0.2^*$	&	23	\\
\cite{mak2025a}	&	7	&	1.4	&	major	&	(1)	&	67.4$^\dagger$	&	$2.47 \pm 0.15$ &	15 \\
\hline
\end{tabular}
\\
$^\#$including bound galaxies; $^\dagger$value is fixed a priori; $^*$inferred from Eq.~(2) in \cite{kas2018} with $r_0=(0.85\pm 0.03)$~Mpc and $\Omega_m=0.315$. 
\textbf{References:} (1) \cite{bau2020}; (2) \cite{pei2008}; (3) \cite{san1986}; (4) \cite{pen2014}. 
\end{table*}

\end{document}